\documentclass[twocolumn,trackchanges]{aastex701}

\usepackage{amsmath}
\usepackage{graphicx}
\usepackage{dcolumn}
\usepackage{bm}
\usepackage{epsfig}
\usepackage{amssymb,latexsym,mathrsfs}
\usepackage{enumitem}
\usepackage{color}
\usepackage{hyperref}
\usepackage{subcaption}
\usepackage{natbib}
\usepackage[utf8]{inputenc}
\usepackage[T1]{fontenc}

\makeatletter
\let\frontmatter@title@above\relax
\makeatother

\begin{document}

\title{Far from home: Understanding the large offsets of short gamma-ray bursts with POSYDON}

\author[0000-0001-6932-8715]{Ish Gupta}\email[show]{ishgupta@berkeley.edu}
\affiliation{Department of Physics, University of California, Berkeley, CA 94720, USA}
\affiliation{Department of Physics and Astronomy, Northwestern University, 2145 Sheridan Road, Evanston, IL 60208, USA}
\affiliation{Center for Interdisciplinary Exploration and Research in Astrophysics (CIERA), Northwestern University, 1800 Sherman Ave, Evanston, IL 60201, USA}

\author[0000-0002-6064-388X]{Abhishek Chattaraj}\email{a.chattaraj@ufl.edu}
\affiliation{Department of Physics, University of Florida, 2001 Museum Rd, Gainesville, FL 32611, USA}

\author[orcid=0000-0001-5867-5033]{Debatri Chattopadhyay}\email{debatri.chattopadhyay@ttu.edu}
\affiliation{Department of Physics \& Astronomy, Texas Tech University, Lubbock, TX 79409, USA}

\author[0000-0002-0147-0835]{Michael Zevin}\email{mzevin@adlerplanetarium.org}
\affiliation{The Adler Planetarium, 1300 South DuSable Lake Shore Drive, Chicago, IL, 60605, USA}
\affiliation{Center for Interdisciplinary Exploration and Research in Astrophysics (CIERA), Northwestern University, 1800 Sherman Ave, Evanston, IL 60201, USA}
\affiliation{NSF-Simons AI Institute for the Sky (SkAI), 172 E. Chestnut St., Chicago, IL 60611, USA}

\author[0000-0002-7374-935X]{Wen-fai Fong}\email{wfong@northwestern.edu}
\affiliation{Center for Interdisciplinary Exploration and Research in Astrophysics (CIERA), Northwestern University, 1800 Sherman Ave, Evanston, IL 60201, USA}

\author[0000-0001-9236-5469]{Vicky Kalogera}\email{vicky@northwestern.edu}
\affiliation{Center for Interdisciplinary Exploration and Research in Astrophysics (CIERA), Northwestern University, 1800 Sherman Ave, Evanston, IL 60201, USA}
\affiliation{Department of Physics and Astronomy, Northwestern University, 2145 Sheridan Road, Evanston, IL 60208, USA}
\affiliation{NSF-Simons AI Institute for the Sky (SkAI), 172 E. Chestnut St., Chicago, IL 60611, USA}

\begin{abstract}
The wide range of galactocentric offsets observed for short gamma-ray bursts (SGRBs) raises questions about how their double neutron star (DNS) progenitors evolve and migrate before merger. We investigate this using 25 DNS populations generated with POSYDON, following their trajectories through the gravitational potentials of 70 observed SGRB hosts while accounting for host-specific star-formation histories and host-association selection. Both moderate- and strong-kick prescriptions are statistically consistent with the observed offsets. Strong kicks provide the closest match to the full sample, while moderate kicks better reproduce offsets in the most confidently associated hosts. Across our galaxy models, $\simeq20$--$30\%$ of merging DNSs produced under the strong-kick prescription become gravitationally unbound from their hosts, compared with less than $2\%$ under moderate kicks. Roughly $20\%$ of strong-kick mergers would also fail the criterion for association with their true host, compared with only a few percent under moderate kicks. Nevertheless, $\simeq 10$–$30\%$ of DNS mergers have delay times shorter than 100 Myr across kick prescriptions, limiting the distances even strongly kicked binaries can travel. The predicted offsets also depend appreciably on host-galaxy assumptions: more extended progenitor birth distributions increase the median offsets under moderate kicks by approximately $50\%$ in late-type galaxies, while accounting for galaxy evolution reduces median offsets in early-type hosts by factors of $\simeq2$--$3$. Our results show that the observed SGRB offsets cannot be interpreted in terms of natal kicks alone, but depend on the evolutionary pathways of their progenitors and the galactic environments in which they form and merge.
\end{abstract}



\section{Introduction}
\label{sec:intro}

Short-duration gamma-ray bursts (SGRBs) are brief, energetic transients that have long been associated with the mergers of compact object binaries~\citep{1989Natur.340..126E,1992ApJ...395L..83N}. This connection gained substantial observational support with the first arcsecond-scale localizations of SGRB afterglows in the \textit{Swift} era, which enabled the identification of their host galaxies and the measurement of their galactocentric offsets \citep{Fox:2005kv,Gehrels:2005qk,Hjorth:2005kf}. Unlike long-duration GRBs, which trace young stellar populations in star-forming disks, SGRBs occur in both star-forming and quiescent galaxies and frequently lie outside the regions containing most of the host stellar light~\citep{Fong:2013iia,Berger:2013jza,Nugent:2022paq}. Modern host catalogs find median projected offsets of approximately $5$--$8\,{\rm kpc}$, corresponding to
$\sim1.2$--$1.5$ times the hosts' half-light radius $(R_{\rm half})$, with a tail extending to several tens of kiloparsecs~\citep{Fong:2022mkv}. A substantial fraction of well-localized events also lack a coincident host to deep imaging limits or have uncertain host associations ~\citep{Fong:2022mkv,OConnor:2022lpb}. These observations motivated the interpretation that SGRB progenitors can migrate substantially from their birth sites before merging.

The coincident detection of the gravitational-wave (GW) event GW170817 and GRB~170817A established directly that at least some SGRBs originate from double neutron star (DNS) mergers~\citep{LIGOScientific:2017vwq,Goldstein:2017mmi,Savchenko:2017ffs}. The event was associated with NGC~4993, a quiescent early-type galaxy whose star formation peaked more than $10\,{\rm Gyr}$ ago~\citep{Blanchard:2017csd}, in contrast to the predominantly star-forming galaxies hosting most observed SGRBs~\citep{Nugent:2022paq}. With a projected offset of only $\approx2\,{\rm kpc}$~\citep{LIGOScientific:2017apx,Blanchard:2017csd}, GW170817 reinforced the picture of a population spanning a broad range of host galaxy environments and migration histories.

The galactocentric offset of a DNS merger depends on the motion of the binary through its host galaxy and the time available before merger. Mass loss and natal kicks during the two supernovae (SNe) alter the binary's center-of-mass velocity, while its orbital separation and eccentricity determine the subsequent GW inspiral time. These quantities are not independent: the SNe affect both the systemic recoil and the internal orbit of the surviving binary, and different combinations of these properties can produce similar merger offsets~\citep{Zevin:2019wun,Xu:2026pgu}. Moreover, the masses and orbital configurations at the time of each explosion depend on the preceding binary evolution, including mass transfer and common envelope (CE) interactions  \citep[e.g.,][]{2017ApJ...846..170T}. Consequently, relating the observed offsets to natal kicks requires understanding which binaries survive the SNe, the velocities they acquire, and their subsequent merger times.

The host galaxy further influences how far a binary can travel before merger. A systemic velocity sufficient to eject a binary from a low-mass galaxy may leave the same system bound to a more massive host. Moreover, the gravitational potential experienced by a binary will not remain fixed throughout its lifetime. Systems with long merger delays may have formed when their hosts were less massive and more compact, and subsequently moved through a changing potential as the galaxies grew \citep{Kelley:2010qx,Zevin:2019wun,Mandhai:2021uzd}. The progenitor's birth location introduces another uncertainty. Binaries formed in the outskirts of stellar disks, extended stellar halos, or globular clusters may already lie far from their galactic centers, requiring less subsequent migration or systemic velocities to produce a large offset~\citep{2011MNRAS.413.2004C,Perets:2021pfl}. How these host-galaxy properties combine with binary evolution mechanisms to shape the observed SGRB offset distribution remains uncertain.

Several studies have sought to explain the observed SGRB offset distribution by combining compact binary populations with models of their host galaxies. Combining the observed fraction of hostless SGRBs with constraints on the gravitational potentials of their host galaxies, \citet{Behroozi:2014tca} inferred that $\simeq20\%$ of SGRB progenitors receive natal kicks exceeding $150\,{\rm km\,s^{-1}}$. Using time-dependent galactic potentials for the likely hosts of the highly offset GRBs~070809 and 090515, together with DNS populations generated using \texttt{COSMIC}~\citep{Breivik:2019lmt}, \citet{Zevin:2019wun} found that reproducing these offsets favors natal kicks $\gtrsim200\,{\rm km\,s^{-1}}$ for the second-born neutron star and relatively long inspiral times. They also found that more massive dark matter halos require larger kicks to produce comparable offsets. Complementary constraints from the full SGRB host population likewise favor a minimum delay time of $\simeq180\,{\rm Myr}$ and a steep delay-time distribution, $p(t_{\rm d})\propto t_{\rm d}^{-1.8}$~\citep{Zevin:2022dbo}, although a recent nonparametric analysis finds that shorter delays remain poorly constrained and are permitted by the observations~\citep{Khadkikar:2026saz}. Applying such calculations to a simulated cosmological population, \citet{Mandhai:2021uzd} used the \texttt{zELDA}~\citep{mandhai2020zelda} framework to combine \texttt{BPASS}~\citep{2017PASA...34...58E} and \texttt{COSMIC} binary populations with evolving galaxies from the EAGLE simulation~\citep{McAlpine:2015tma}. They found that binaries more readily escape low-mass galaxies, whereas massive spiral and elliptical hosts retain a larger fraction of mergers within $\simeq10\,{\rm kpc}$. Depending on the binary population, their models predict that approximately $16$--$35\%$ of mergers would appear observationally hostless, with higher systemic velocities generally producing more distant mergers. More recently, \citet{Gaspari:2025wlx} modeled individual observed SGRB hosts using static galactic potentials and \texttt{BPASS} binary populations. They found that the high-velocity tail of the natal-kick distribution plays an important role, but its effect depends on the host morphology: stronger kicks can produce too many large-offset mergers in late-type galaxies, while helping to explain the extended offsets observed around early-type hosts. The agreement with observations also depends on how the host potentials are modeled, and they found no strong overall preference among the kick prescriptions considered.

\begin{figure*}[t]
    \centering
    \includegraphics[width=0.90\textwidth]{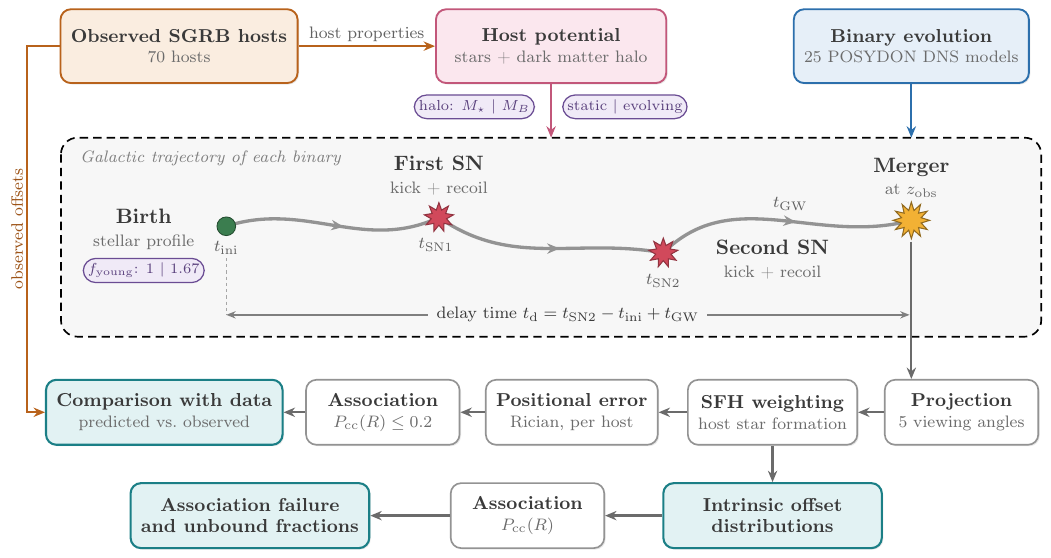}
    \caption{
    Overview of the modeling and analysis framework. The observed SGRB host catalog provides the galaxy properties used to construct the gravitational potentials, while \texttt{POSYDON} supplies the DNS populations and their evolutionary histories. We follow these binaries from birth through both SNe to merger, obtaining projected offset distributions weighted by the host star-formation histories. The intrinsic predictions are used to study binary migration, gravitational escape, and host-association failure, while accounting for positional uncertainties and host-association selection enables comparison with the observed offsets.
    }
    \label{fig:pipeline}
\end{figure*}

In this work, we investigate the dependence of SGRB offsets on
the evolutionary histories of their DNS progenitors using populations generated with the binary population synthesis code \texttt{POSYDON}~\citep{2023ApJS..264...45F,2025ApJS..281....3A} at solar metallicity. \texttt{POSYDON} interpolates across grids of detailed single- and binary-star evolution models computed with \texttt{MESA}~\citep{2011ApJS..192....3P,2013ApJS..208....4P,2015ApJS..220...15P,2018ApJS..234...34P,2019ApJS..243...10P,2023ApJS..265...15J}. By following the internal structures of both non-degenerate stars during binary interactions, these calculations provide a more physically detailed treatment of mass-transfer stability and envelope binding energies. This is particularly relevant for merger offsets because the preceding binary evolution determines the masses and orbital configurations at each SN, thereby influencing which systems survive, the systemic recoils they acquire, and their subsequent merger delay times. We adopt the 25 DNS populations of \citet{Chattaraj:2025rig}, spanning different prescriptions for CE evolution, SN explosions, and natal kicks. Beyond comparing the offsets predicted by different natal-kick prescriptions, we investigate how these uncertain evolutionary
processes affect the relative contributions of different DNS formation channels and the subsequent migration of the surviving
binaries through their host galaxies.

We follow these binaries through the gravitational potentials of 70 observed SGRB hosts, building on the host-galaxy framework of \citet{Gaspari:2025wlx}, who employed binary populations generated with \texttt{BPASS} in static galactic potentials. We explore a broader range of galaxy modeling assumptions, including those concerning the dark matter halo properties and the spatial distributions of DNS progenitors, and adopt stellar kinematics appropriate for each host morphology. In particular, we account for the evolution of the galactic potentials and stellar distributions over the lifetimes of the binaries, allowing us to assess the limitations of the static-galactic-potential approximation. In comparing the predicted merger offsets with observations, we account for host-specific star-formation histories, positional uncertainties, and the selection imposed by host-association criteria on the simulated populations. We complement this comparison with an analysis of the intrinsic merger delay-time distributions, systemic recoils, and evolutionary pathways of the surviving DNSs to identify the binary evolution mechanisms responsible for the predicted offsets. Our aim is to understand the relative importance of binary evolution and galactic environments in shaping the observed SGRB offset distribution, and to examine how uncertainties in both affect the apparent preference for strong natal kicks among SGRBs with large offsets.

The remainder of this paper is organized as follows. Section~\ref{sec:methods} describes the SGRB host sample, the \texttt{POSYDON} DNS populations, and our procedure for constructing host potentials and evolving the binaries to merger. Section~\ref{sec:offset-dist} presents the predicted offset distributions, their dependence on binary evolution and host properties, and the effects of host-association selection. We summarize our main conclusions in Section~\ref{sec:concl}.


\section{Methods}
\label{sec:methods}

We combine populations of merging DNSs generated with \texttt{POSYDON}
\footnote{The version of \texttt{POSYDON} used by ~\citet{Chattaraj:2025rig} corresponds to commit \texttt{f4d68ed} in the public repository at \url{https://github.com/POSYDON-code/POSYDON/}.}
at solar metallicity~\citep{Chattaraj:2025rig} with galactic potentials constructed from the observed properties of SGRB host galaxies. We retain the model identifiers introduced by \citet{Chattaraj:2025rig} throughout this work. For each combination of host and binary population model, we assign the binaries' birth positions and galactocentric velocities, and follow their center-of-mass trajectories through both SNe and the subsequent GW inspiral to merger. We consider different prescriptions for the host gravitational potential, its evolution with redshift, and the spatial distribution of DNS progenitors. We then project the birth and merger locations along isotropically distributed lines of sight and weight the resulting offsets using the inferred star-formation history of each host. The modeling and analysis framework is summarized in Figure~\ref{fig:pipeline}.

The resulting distributions provide host-specific predictions for the projected merger offsets, which we compare with the observed SGRB offsets on a host-by-host basis. This allows us to assess the consistency of each binary population model with the observations while accounting for differences in the properties of individual hosts. We primarily consider projected offsets normalized by the host half-light radius, $R/R_{\rm half}$. A large physical separation is not necessarily unusual in an extended galaxy, whereas the same separation in a compact host may place the merger well beyond the bulk of its stellar distribution. Thus, normalized offsets provide a more informative measure of merger locations relative to the characteristic sizes of their hosts, particularly when comparing galaxies with different sizes and morphologies.

We also calculate the probability of chance coincidence, $P_{\rm cc}$, for each simulated merger to estimate the fraction of events for which the true host would fail the adopted association criterion. In the following subsections, we describe each stage of the calculation and the main modeling assumptions; further implementation details are provided in Appendix~\ref{appsec:detailed_modeling}. We adopt a flat $\Lambda$CDM cosmology with $H_0=67.77\,{\rm km\,s^{-1}\,Mpc^{-1}}$ and $\Omega_m=0.307$ \citep{Planck:2013pxb}.

\subsection{Host-galaxy modeling}
\label{subsec:gal-model}

We model each SGRB host following the framework of \citet{Gaspari:2025wlx}, with modifications to the dark matter halo, the treatment of galaxy evolution, and the spatial distribution of binary progenitors. The host models are constructed from the observed morphology, rest-frame absolute $B$-band magnitude $M_B$, stellar mass $M_\star$, $R_{\rm half}$, S\'ersic index $n$, and redshift $z$. These properties are taken from Table~A1 of \citet{Gaspari:2025wlx}, using the median values from samples of 70 SGRB hosts reported in \citet{Nugent:2022paq}.

\citet{Nugent:2022paq} classify the SGRB hosts as star-forming, transitioning, or quiescent. Following \citet{Gaspari:2025wlx}, we denote the star-forming hosts as late-type galaxies and model them as disks, while the transitioning and quiescent hosts are grouped as early-type galaxies and modeled as spheroids. The sample comprises 58 late-type and 12 early-type hosts. The host associations are further classified by their probability of chance coincidence, $P_{\rm cc}$, into Gold ($P_{\rm cc}\leq0.02$), Silver ($0.02<P_{\rm cc}\leq0.10$), and Bronze ($0.10<P_{\rm cc}\leq0.20$) samples, comprising 42, 20, and 8 hosts, respectively~\citep{Fong:2022mkv,Gaspari:2025wlx}. When measurements of $R_{\rm half}$ or $n$ are unavailable, we adopt the corresponding catalog estimates of $R_{\rm half}$ based on mass--size relations \citep{vanderWel:2014wba} and assume $n=1$ for late-type hosts and $n=4$ for early-type hosts. These alternative prescriptions are required for a substantial fraction of the sample, including 24 of the 42 Gold hosts. These approximations introduce additional uncertainties in the adopted galaxy models that are not explicitly explored here.

\subsubsection{Galactic potential}
\label{subsubsec:galactic_potential}

For each host, we construct the gravitational potential as the sum of its stellar and dark matter halo components. The host morphology determines the geometry of the stellar component, while its stellar mass sets the normalization of the stellar potential.  We consider two prescriptions for normalizing the dark matter halo, based on either the host's stellar mass or its $B$-band luminosity.

We describe the stellar light distribution using a S\'ersic profile, characterized by $R_{\rm half}$ and $n$. For late-type hosts, we represent the stellar mass distribution by a double-exponential disk with radial scale length $h_R=R_{\rm half}/b_1$ and vertical scale height $h_z=0.2h_R$, where $b_1$ is the S\'ersic coefficient for $n=1$. The disk is normalized to the measured $M_\star$, and its gravitational potential is evaluated using the three-component Miyamoto--Nagai approximation to an exponential disk \citep{Flynn:1996ej,Smith:2015uma}, implemented in \texttt{galpy} through \texttt{MN3ExponentialDiskPotential} \citep{Bovy:2014vfa}. The measured S\'ersic index, when available, is used for sampling the binary birth locations.

For early-type hosts, we instead assume a spherical stellar distribution in which mass follows light. We deproject the S\'ersic profile using the Prugniel--Simien approximation \citep{1997A&A...321..111P}, with the correction of \citet{2020A&A...635A..20V}, and construct the corresponding potential using the self-consistent-field method of \citet{1992ApJ...386..375H}, implemented as \texttt{SCFPotential} in \texttt{galpy}. The normalization of the deprojected density profile is set by $M_\star$.

\begin{figure}
    \centering
    \includegraphics[width=0.85\columnwidth, trim={0.4cm 0.4cm 0.4cm 0.4cm}, clip]{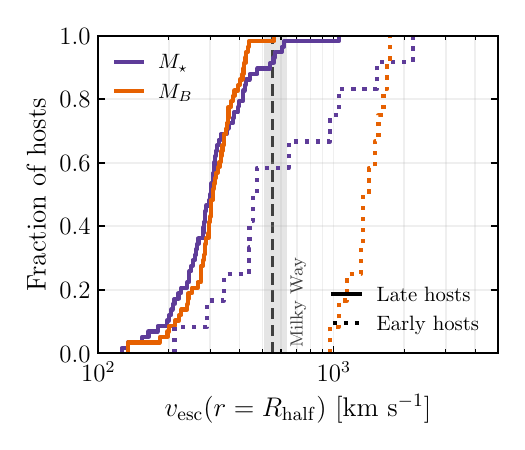}
    \caption{
    Cumulative distributions of the escape velocities evaluated at the half-light radii of SGRB host galaxies. Solid and dotted curves correspond to late- and early-type hosts, respectively, while purple and orange indicate the $M_{\star}$- and $M_B$-based halo prescriptions. The gravitational potentials are constructed at the observed redshift of each host, with the stellar component held fixed between the two prescriptions. The vertical dashed line and shaded band mark the Milky Way's median escape speed and 68\% interval at its half-light radius ($R_{\rm half} = 5.75$ kpc; \citet{2024NatAs...8.1302L}) in the 5–6 kpc bin of the Gaia DR3 escape-speed profile of \citet{Roche:2024gcl}.
    }
    \label{fig:host_escape_velocity}
\end{figure}

For the dark matter component, we adopt a spherical cored logarithmic halo with the circular speed curve
\begin{equation}
\label{eq:log_reference_vcirc}
    v_{c,h}(r) =
    v_h\frac{r}{\sqrt{r^2+r_h^2}},
\end{equation}
where $r_h$ is the core radius and $v_h$ sets the asymptotic circular velocity. This profile follows the logarithmic halo framework adopted by \citet{Gaspari:2025wlx}, following~\citet{2011MNRAS.413.2004C}, but with an important modification. An untruncated logarithmic halo has formally infinite mass and escape velocity, making it unsuitable for distinguishing binaries that remain gravitationally bound to their hosts from those that escape. We truncate the halo at its virial radius $r_{200}$, defined as the radius enclosing a mean density of 200 times the critical density of the Universe at redshift $z$. Outside this radius, the halo potential is Keplerian, corresponding to the total mass enclosed within $r_{200}$. This construction preserves the logarithmic circular speed profile within the halo while yielding a finite total mass and escape velocity.

Our baseline model determines the halo normalization from the observed $M_{\star}$. We infer the virial mass $M_{200}$ by inverting the redshift-dependent stellar-to-halo mass relation of \citet{2013MNRAS.428.3121M}, and obtain the concentration $c_{200}$ from the relation of \citet{Dutton:2014xda}. The circular speed normalization is chosen such that the mass enclosed within the virial radius $r_{200}$ is exactly $M_{200}$.

As an alternative, we normalize the halo using the observed $M_B$ and the morphology-dependent scaling relations adopted by \citet{Gaspari:2025wlx}. These relations, based on \citet{Thomas:2008ds} for early-type hosts and \citet{Kormendy:2014rfa} for late-type hosts, determine $v_h$ and $r_h$ directly from the luminosity, with $r_{200}$ then determined self-consistently from the resulting halo profile.

The effect of the two halo prescriptions on the host gravitational potentials is illustrated in Figure~\ref{fig:host_escape_velocity}, which compares their escape velocities at the half-light radii. Most late-type hosts in our catalog have shallower potentials than the Milky Way ($v_{\rm esc}(R_{\rm half}) = 552^{+86}_{-44}\,{\rm km\,s^{-1}}$; \citealt{Roche:2024gcl}), reflecting their typically lower $M_{\star}$. Four late-type hosts with $M_{\star}$ within 0.3 dex of that of the Milky Way have escape velocities of $540$--$620\,{\rm km\,s^{-1}}$, consistent with this estimate. For the most massive early-type host (GRB 050509B; $\log_{10}(M_\star/M_\odot)=11.46$), the two prescriptions yield $v_{\rm esc}(R_{\rm half})\approx1700$--$2200\,{\rm km\,s^{-1}}$. For comparison, the giant elliptical M87 has inferred escape velocity lower limits of $\simeq1000\,{\rm km\,s^{-1}}$ at 47 kpc (from the enclosed dynamical mass of \citet{2011ApJ...729..129M}). While deeper potentials are plausible for massive ellipticals, the $M_B$-based prescription yields escape velocities exceeding $1000\,{\rm km\,s^{-1}}$ even for early-type hosts with relatively modest stellar masses. Hence, we adopt the $M_{\star}$-based prescription as our fiducial model, while retaining the $M_B$-based prescription to examine how uncertainties in the host halo affect the predicted merger offsets. The adopted scaling relations and numerical construction of the truncated potential are described in Appendix~\ref{appsubsubsec:halo_scalings}.


\subsubsection{Redshift evolution of the host galaxy}
\label{subsubsec:host_evolution}

Binaries with long delay times may have formed when their host galaxies were less massive and more compact. To investigate the effect of this evolution on the predicted offsets, we consider both static and evolving galaxy models. In our fiducial prescription, the host potential is constructed at the observed redshift $z_{\rm obs}$ and held fixed throughout the binary's lifetime. In the evolving prescription, the masses and characteristic sizes of the host are allowed to change between binary formation and merger.

For each binary, we fix the merger epoch at $z_{\rm obs}$ and determine its formation redshift from $t_{\rm U}(z_{\rm form})= t_{\rm U}(z_{\rm obs})-t_{\rm d}$, where $t_{\rm U}(z)$ is the age of the Universe and $t_{\rm d}$ is the delay time from stellar binary formation to compact binary merger. We reconstruct the host at earlier epochs by evolving its halo mass backward from $z_{\rm obs}$ using the mean dark matter accretion rate of \citet{Fakhouri_2010}. The stellar mass is evolved using the relative change predicted by the stellar-to-halo mass relation of \citet{2013MNRAS.428.3121M}, while $R_{\rm half}$ follows the empirical mass--size and redshift relations of \citet{vanderWel:2014wba}. Both quantities are normalized to reproduce the observed host properties at $z_{\rm obs}$.

We hold the host morphology and S\'ersic index fixed during its evolution. Since the empirical stellar relations are calibrated over a limited redshift range, we also freeze $M_{\star}$ and $R_{\rm half}$ above $z=2.5$, while allowing the dark matter halo to continue evolving. To follow the binary through the changing gravitational potential, we construct host models at successive epochs and integrate its trajectory over consecutive time intervals. The potential is held fixed within each interval and updated for the next, with the binary's final position and velocity providing the initial conditions for the subsequent integration. Further details of the numerical implementation are provided in Appendix~\ref{appsubsubsec:evolving_potential}.


\subsubsection{Binary birth positions and velocities}
\label{subsubsec:birth_pos_vel}

In our fiducial model, we assume that DNS progenitors at zero-age main sequence are born following the stellar light distribution of their host, as in \citet{Gaspari:2025wlx}. 
Far-ultraviolet (FUV) emission predominantly traces young, massive stars, whereas optical and near-infrared emission receive increasing contributions from older stellar populations. Using radial surface-brightness profiles of 18 nearby, nearly face-on spiral galaxies, \citet{2017A&A...605A..18C} find mean exponential scale lengths of $0.40\,r_{25}$ in FUV, $0.25$--$0.26r_{25}$ in optical bands, and $0.24\,r_{25}$ at $3.6\,\mu$m, where $r_{25}$ is the radius of the $B$-band $25\,{\rm mag\,arcsec^{-2}}$ isophote. Thus, the FUV emission is approximately $1.5$--$1.6$ times more extended than the optical light, in which most of the half-light radii of our SGRB hosts were measured, and $1.67$ times more extended than the emission at $3.6\,\mu$m. Motivated by this difference, we consider an alternative birth distribution in which the radial scale of DNS progenitors is increased by a factor of $1.67$ relative to the reference stellar light profile.

For late-type hosts, we draw the cylindrical birth radius from a projected S\'ersic profile,
\begin{equation}
\label{eq:disk_birth_radius}
    p(R)\,dR \propto
    R\exp\left[
    -b_n\left(
    \frac{R}{f_{\rm young}R_{\rm half}}
    \right)^{1/n}
    \right]dR,
\end{equation}
where $f_{\rm young}$ controls the radial extent of the progenitor birth distribution. We adopt $f_{\rm young}=1$ in our fiducial model, corresponding to births tracing the reference stellar light profile, and consider $f_{\rm young}=1.67$ as an alternative motivated by the more extended FUV emission. Changing $f_{\rm young}$ modifies only the radial distribution of binary birth locations, leaving the stellar mass distribution and gravitational potential unchanged.

The azimuthal angle is drawn uniformly over $[0,2\pi)$, while the vertical birth position is sampled from the exponential vertical density profile of the stellar disk. The initial velocity is taken to be purely azimuthal, with $v_\phi=v_c(R)$ evaluated in the midplane of the total host potential and $v_R=v_z=0$. Thus, binaries are initialized as members of a rotating disk with the finite vertical extent of its stellar component, unlike the infinitely thin birth disk adopted by \citet{Gaspari:2025wlx}.

For early-type hosts, we instead sample the three-dimensional birth locations from the deprojected stellar density, with isotropically distributed angular coordinates. We do not apply the extended young-star prescription to these hosts. Since early-type galaxies are modeled as nonrotating, velocity-dispersion-supported spheroids, we draw the three Cartesian velocity components from isotropic, zero-mean, Gaussian distributions, with the velocity dispersion determined by the spherical Jeans equation in the combined stellar and halo potential~\citep{1993ApJS...86..389H}. This differs from \citet{Gaspari:2025wlx}, who initialized binaries on circular galactocentric orbits irrespective of host morphology.

For evolving hosts, the birth positions and velocities are instead sampled from the stellar distribution and gravitational potential at the snapshot nearest each binary's formation epoch, using the redshift-dependent host properties described in Section~\ref{subsubsec:host_evolution}. Further details of the numerical sampling are provided in Appendix~\ref{app:birth_sampling}.

Together, the two halo-normalization prescriptions ($M_\star$ or $M_B$), two treatments of host evolution (static or evolving), and two birth-radius prescriptions ($f_{\rm young}=1$ or $1.67$) define eight galaxy models. Our fiducial configuration uses the $M_{\star}$-anchored halo, a static host potential, and $f_{\rm young}=1$. We vary these assumptions to investigate how uncertainties in the host gravitational potential and progenitor birth locations affect the predicted merger offsets.


\subsection{Binary populations and galactic trajectories}
\label{subsec:binary_and_orbits}

\subsubsection{POSYDON DNS populations}
\label{subsubsec:posydon_models}

The galactic trajectories described in the following subsection require a realistic population of merging DNS systems together with their evolutionary histories. To this end, we use the 25 DNS population models of~\citet{Chattaraj:2025rig} generated with \texttt{POSYDON}. These models explore a broad range of currently uncertain binary evolution assumptions by varying the treatment of CE evolution, CE efficiency $\alpha_{\rm CE}$, hydrogen abundance threshold used to define the core--envelope boundary, the SN explosion prescription, and the natal-kick prescription. The complete set of model assumptions is summarized in Table~2 of~\citet{Chattaraj:2025rig}.

The CE models comprise a one-phase (1P) prescription and two variants of a two-phase prescription. Following the initial CE phase, a thin hydrogen-rich layer remains surrounding the donor's core. In the 1P prescription, this material is retained by the stripped donor star, whereas in the two-phase prescriptions it is removed either through fully non-conservative mass transfer (2PMT), carrying the specific orbital angular momentum of the accretor, or through stellar winds (2PWL), carrying that of the donor. The SN prescriptions include the models of ~\citet{Sukhbold:2015wba} (S16), \citet{Patton:2020tiy} (PS20), and the rapid (F12r) and delayed (F12d) prescriptions of~\citet{Fryer:2011cx}. The natal-kick prescriptions include the Hobbs-Maxwellian model (Hobbs-Max; \citealp{Hobbs:2005yx}), with dispersions of $\sigma_{\rm CCSN}=265\,{\rm km\,s^{-1}}$ for Fe-core-collapse SNe and $\sigma_{\rm ECSN}=20\,{\rm km\,s^{-1}}$ for electron-capture SNe; an asymmetric-ejecta prescription (AsymEj), adapted from \citet{Janka:2016nak} as detailed in Equation~(2) of \citet{Chattaraj:2025rig}; the ejecta-to-remnant-mass relation of \citet{Richards:2022fnq} (Linear); and a low-dispersion ($\sigma=20\,{\rm km\,s^{-1}}$) Maxwellian model (Low-Max), applied irrespective of SN type. The 25 populations comprise 9 Hobbs-Max, 11 AsymEj, 4 Linear, and 1 Low-Max model. 

Comparing these populations with the observed Galactic DNS orbital-period and eccentricity distributions, \citet{Chattaraj:2025rig} found that the lower-kick prescriptions, particularly AsymEj and Linear, provide better overall agreement than Hobbs-Max. Such comparisons are still informative; however, the observed orbital periods and eccentricities of Galactic DNSs may not exactly trace their intrinsic distributions due to radio selection effects \citep{2013MNRAS.432.1303B, 2020MNRAS.494.1587C, 2021MNRAS.504.3682C}. The differences are also reflected in their predicted local DNS merger rates. While most models adopting AsymEj, Linear, or Low-Max produce rates of $\mathcal{O}(10)-\mathcal{O}(100)$ $\mathrm{Gpc^{-3}\,yr^{-1}}$, broadly consistent with estimates from Galactic DNS observations and gravitational-wave detections, the Hobbs-Max populations yield only $\simeq1$--$8\,\mathrm{Gpc^{-3}\,yr^{-1}}$. This low formation efficiency arises primarily because strong kicks disrupt many progenitors at the first SN (SN1). The resulting low merger rates are also difficult to reconcile with the observed SGRB population if most SGRBs originate from DNS mergers \citep{DeSantis:2026wfw,Kunnumkai:2026jxw,Fishbach:2026vxv}. Moreover, \citet{Disberg:2026gfy} identified a missing Jacobian in the original~\cite{Hobbs:2005yx} analysis of logarithmically binned pulsar velocities, which led to an overestimate of the inferred kick velocities. Hence, we use Hobbs-Max and Low-Max as benchmarks for strong and weak natal kicks, respectively, rather than as preferred descriptions of DNS natal kicks.

\begin{figure}
    \centering
    \includegraphics[width=0.85\columnwidth, trim={0.4cm 0.4cm 0.4cm 0.4cm}, clip]{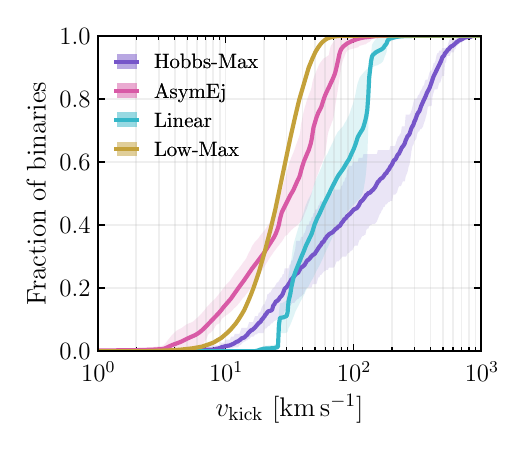}
    \caption{
    Cumulative distributions of natal-kick magnitudes for the four prescriptions considered in this work, restricted to DNS systems that survive both SNe. For each prescription, the solid curve shows the mean cumulative distribution, while the shaded region encompasses the full variation across the \texttt{POSYDON} models described in \citet{Chattaraj:2025rig}. No model-to-model variation is shown for Low-Max, which contains only one population model.
    }
    \label{fig:natal_kick_distributions}
\end{figure}

Figure~\ref{fig:natal_kick_distributions} compares the natal-kick distributions of binaries that survive both SNe to form DNS systems. Hobbs-Max retains the broadest distribution, with a substantial high-velocity tail extending beyond $200\,{\rm km\,s^{-1}}$, whereas Low-Max produces predominantly small kicks. The AsymEj and Linear prescriptions lie between these extremes and vary across the constituent population models, but, like Low-Max, are dominated by kicks below $\simeq100\,{\rm km\,s^{-1}}$. Accordingly, we refer to Hobbs-Max as the strong-kick prescription and collectively group AsymEj, Linear, and Low-Max as moderate-kick prescriptions throughout this work. This distinction is particularly relevant to merger offsets, since larger natal kicks can impart substantial systemic recoils to binaries that survive both explosions.

For every DNS that survives both SNe, we extract the binary properties required to reconstruct its subsequent evolution within the host galaxy. These include the formation time of the progenitor stellar binary and the times of both SNe, the component masses immediately before and after each explosion, the pre- and post-SN orbital separations and eccentricities, and the magnitude and orientation of each natal kick. Together, these quantities determine both the evolution of the binary's center-of-mass velocity following each SN and the GW inspiral time after the second explosion~\citep{1964PhDT........51P}.

All 25 populations were computed assuming solar metallicity. Consequently, while our analysis captures the impact of uncertainties in binary evolution physics, it does not account for variations in DNS formation associated with the metallicity of the host galaxy or its evolution with redshift.


\subsubsection{Sampling the intrinsic DNS populations}
\label{subsubsec:intrinsic_sampling}

The 25 population models of~\citet{Chattaraj:2025rig} produce substantially different numbers of DNS systems that survive both SNe, ranging from approximately $\mathcal{O}(10)$ to $\mathcal{O}(10^4)$. To obtain the same number of realizations for each host and model, we generate 5000 realizations for every host--model combination by sampling the surviving DNS population with replacement. All surviving DNS systems within a given population model are assigned equal probability at this stage.

Repeated draws of the same DNS retain the same binary evolution history, but each draw is assigned an independent birth position and velocity from the host-specific distribution described in Section~\ref{subsubsec:birth_pos_vel}. This procedure equalizes the number of galactic-trajectory realizations across the hosts and models but does not alter the intrinsic binary diversity of sparsely populated models.


\subsubsection{SN kicks and orbit integration}
\label{subsubsec:trajectory_integration}

After assigning each binary its birth position and velocity, we follow its center-of-mass trajectory through the host potential from formation to merger. The two SNe alter this motion through natal kicks and recoil from mass loss, while also modifying the binary's orbital parameters.

The natal kicks provided by \texttt{POSYDON} are defined relative to the pre-SN orbit and must be transformed into the galactocentric frame. We reconstruct the orbital configuration at each explosion using the pre-SN component masses, semi-major axis, eccentricity, and mean anomaly. By solving Kepler's equation, we obtain the instantaneous orbital separation and relative velocity, including its radial and tangential components for eccentric orbits. Since \texttt{POSYDON} does not specify the orientation of the binary within its host galaxy, we initially align its orbital angular momentum with that of its galactocentric motion, $\boldsymbol{r}_0\times\boldsymbol{V}_0$. The first SN can subsequently tilt the binary orbital plane, whose updated orientation is used when reconstructing the second SN. As shown in Section~\ref{subsec:galaxy_models}, adopting isotropically distributed initial orbital orientations instead has a negligible effect on the population-level merger offset distributions and does not alter our conclusions.

With the pre-SN orbital configuration established, we transform the natal kick into the galactocentric frame and apply it to the exploding star. The post-SN center-of-mass velocity is then calculated from the updated component masses and velocities, accounting for both the natal kick and the Blaauw recoil associated with instantaneous mass loss \citep{1961BAN....15..265B}. We integrate the binary's galactocentric trajectory between the two SNe, using its post-SN1 systemic velocity as the initial condition. At the second SN (SN2), we apply the same procedure to the instantaneous galactocentric velocity, while using the orbital angular momentum updated by SN1 to determine the orientation of the binary's internal orbit.

\begin{figure*}
    \centering
    \includegraphics[width=0.85\linewidth, trim={0.4cm 0.4cm 0.4cm 0.4cm}, clip]{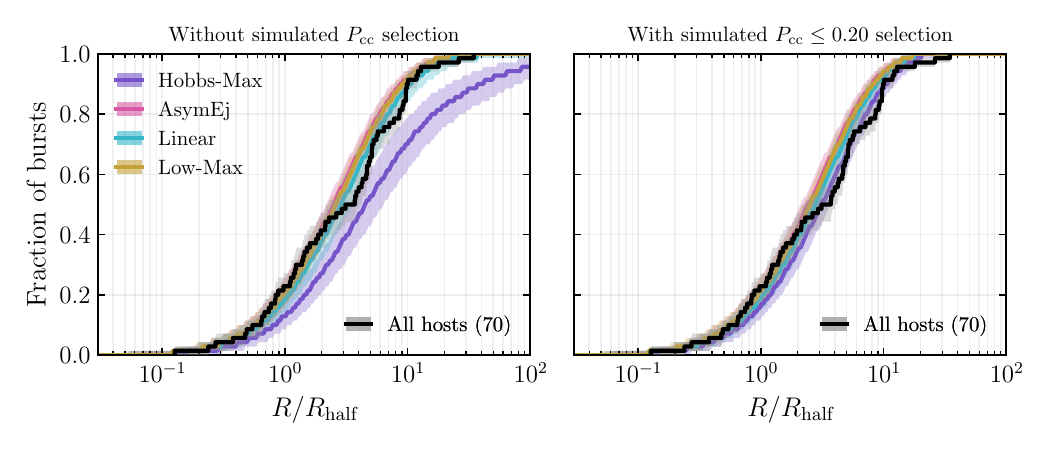}
    \caption{
    Observed (black) and predicted (colored) cumulative distributions of projected offsets normalized by the host half-light radius, $R/R_{\rm half}$, for 70 SGRB hosts. Shaded regions indicate the $1\sigma$-equivalent (16$^\text{th}$--84$^\text{th}$ percentile) intervals from bootstrap resampling of the observations and realizations of the four natal-kick families. Simulated offsets also include host-specific positional uncertainties. Without host-association selection (left), the kick prescriptions predict different offset distributions at large separations. Since the observed host sample is itself selected using $P_{\rm cc}$-based association criteria, we apply the same upper threshold of $P_{\rm cc}\leq0.20$ to the simulations (right). This preferentially removes large offset bursts, bringing the predicted distributions into closer agreement with one another and with the observations.
    }
    \label{fig:offset_ecdf_data_comp}
\end{figure*}

Following the second SN, we calculate the GW inspiral time from the masses, semi-major axis, and eccentricity of the surviving DNS, using the fitting formula of \citet{Mandel:2021fra}. We then integrate its center-of-mass trajectory over this inspiral time to obtain the three-dimensional merger position. Further details of the coordinate transformations, velocity calculations, and trajectory integration are provided in Appendix~\ref{appsubsec:kick_geometry}.

For the static models, we evolve the binaries in the host potential constructed at $z_{\rm obs}$, keeping it fixed throughout their evolution from birth to merger. In the evolving models, the potential instead changes along each trajectory to account for the growth of the host galaxy over the binary's lifetime. This is implemented using a sequence of host potentials evaluated at different epochs, as detailed in Appendix~\ref{appsubsubsec:evolving_potential}.


\subsubsection{Star formation history weighting and projection}
\label{subsubsec:sfh_projection}

The simulated DNS populations do not yet account for the star formation histories of their respective hosts. In particular, binaries with long delay times may not have formed early enough to merge at the observed host redshift. To account for this, we weight the simulated populations using the delayed-$\tau$ star formation histories inferred by \citet{Nugent:2022paq} and adopted by \citet{Gaspari:2025wlx},
\begin{equation}
\label{eq:delayed_tau_sfh}
    {\rm SFR}(t) \propto t\exp\left(-\frac{t}{\tau}\right),
\end{equation}
where $t$ is measured from the onset of star formation and $\tau$ is the host-specific star formation timescale. The host catalog provides the mass-weighted stellar age $t_m$, rather than the time elapsed since the onset of star formation. For each host, we infer the latter, $t_{\rm age}$, by requiring the delayed-$\tau$ history to reproduce the reported $t_m$, as detailed in Appendix~\ref{appsec:detailed_modeling}.

For each simulated DNS, the total formation-to-merger delay is $t_{\rm d}=(t_{\rm SN2}-t_{\rm ini})+t_{\rm GW}$, where $t_{\rm ini}$ and $t_{\rm SN2}$ are the binary formation and second-SN times provided by \texttt{POSYDON}. A binary merging at the observed host epoch must have formed at $t_{\rm form}=t_{\rm age}-t_{\rm d}$, measured from the onset of star formation. Systems with $t_{\rm form}<0$ are assigned zero weight, while the remaining binaries are weighted according to the star-formation rate at their respective formation times.

To obtain the observable offsets, we project the galactocentric birth and merger positions of each binary onto the plane of the sky for five isotropically distributed viewing directions, using the same direction for both positions. This yields 25,000 projected realizations for each host--model combination. We then resample these realizations with replacement, assigning
each binary a weight proportional to the host's star-formation rate at the time its progenitor stellar binary formed. We retain 25,000 projected offsets in the final distribution, which we use to compare the predicted merger locations with the observed SGRB offsets. The corresponding projected birth positions allow us to examine how far binaries migrate before merger.


\subsection{Probability of chance coincidence}
\label{subsec:pcc_method}

Even when a merger occurs in a particular galaxy, it may not be confidently associated with that host if the galaxy is faint or lies at a large projected separation. To incorporate this observational selection effect, we calculate the probability of chance coincidence, $P_{\rm cc}$, for every simulated offset following the formalism of~\citet{Bloom:2000pq}.

We convert the projected physical offset $R_{\rm proj}$ to an angular separation, $\delta R=R_{\rm proj}/s(z)$, where $s(z)$ is the angular scale at the host redshift in ${\rm kpc\,arcsec^{-1}}$. The chance-coincidence probability is then the Poisson probability of finding
at least one unrelated galaxy of equal or greater brightness within this angular separation,
\begin{equation}
    P_{\rm cc} = 1-\exp(-\eta),
    \qquad
    \eta = \pi\delta R^2\sigma(<m_X),
    \label{eq:pcc}
\end{equation}
where $m_X$ is the apparent magnitude of the host in photometric band $X$, and $\sigma(<m_X)$ is the corresponding surface density of galaxies brighter than $m_X$ in that band~\citep{Hogg:1997mg,Metcalfe:2000nv,Beckwith:2006qi,Capak:2007rx,2012ApJ...756..189F,CANDELSTeam:2013jsl}. Depending on the available host
photometry, $X$ may correspond to one of several optical or near-infrared bands~\citep{Fong:2022mkv}.

The resulting $P_{\rm cc}$ measures whether a merger at the simulated offset would remain plausibly associated with the galaxy in which it originated under the adopted criterion. It does not include the possibility that an unrelated galaxy could yield a smaller $P_{\rm cc}$. Thus, we interpret it as a host-specific association selection function rather than a complete simulation of the host-identification process.


\section{Predicted merger offsets and their astrophysical dependence}
\label{sec:offset-dist}

\begin{figure*}
    \centering
    \includegraphics[width=0.85\linewidth, trim={0.4cm 0.4cm 0.4cm 0.4cm}, clip]{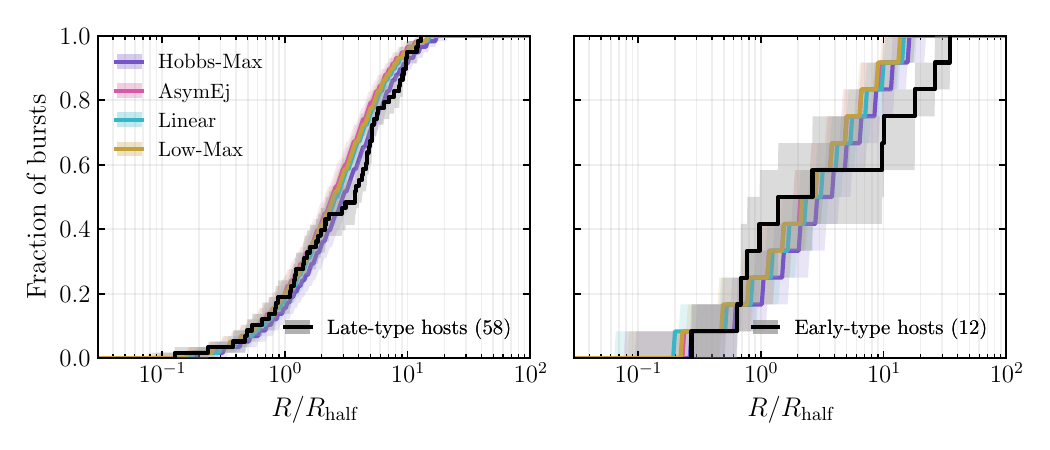}
    \caption{
    Comparison of the observed (black) and predicted (colored) cumulative distributions of $R/R_{\rm half}$ for late-type (left; 58 hosts) and early-type (right; 12 hosts)
    galaxies. The simulated offsets include host-specific positional uncertainties and are restricted to mergers satisfying $P_{\rm cc}\leq0.20$. Solid curves show the median predictions for the four natal-kick prescriptions, while shaded regions indicate the $1\sigma$-equivalent intervals across realizations. 
    }
\label{fig:offset_morphology}
\end{figure*}

We now investigate the merger offsets predicted by the \texttt{POSYDON} DNS populations and their dependence on the underlying binary evolution and host galaxy assumptions. Unless stated otherwise, we adopt our fiducial galaxy model, with a $M_{\star}$-based dark matter halo, a static gravitational potential, and progenitor birth locations following the stellar light distribution ($f_{\rm young}=1$).

In comparing the predictions with observations, we convolve the simulated projected offsets with the reported host-specific measurement uncertainties (see Appendix~\ref{appsubsec:positional_uncertainties}) and account for the finite sampling of the observed and simulated populations~\citep{Fong:2022mkv,Gaspari:2025wlx}. For comparisons between the physical models themselves, however, we use the intrinsic projected offsets, without introducing observational uncertainties. This distinction allows us to examine the underlying differences between the merger populations separately from their appearance in the observed SGRB sample. 

To quantify the agreement with observations, we determine the percentile at which each observed SGRB offset falls within the predicted distribution for its host, after accounting for positional uncertainties and host-association selection. If the predictions are consistent with the observations, these percentiles should be uniformly distributed. We assess this using a Kolmogorov--Smirnov (KS) test.

We begin by comparing the predicted and observed offset distributions, examining the role of host-association selection and whether the agreement persists across different host morphologies. We then turn to the natal-kick prescriptions, tracing how their differences influence the migration of surviving binaries, the fractions of mergers occurring beyond their host potentials or failing the host-association criterion, and the resulting DNS delay-time distributions. Having established the role of binary evolution, we examine how the predicted offsets respond to changes in the host halo, its evolution, and the spatial distribution of progenitor birth locations.

\subsection{Comparison with observed SGRB offsets}
\label{subsec:comp-obs}

We first examine whether the \texttt{POSYDON} populations reproduce the observed range of SGRB offsets, from mergers occurring close to their hosts to those found at large galactocentric separations. Figure~\ref{fig:offset_ecdf_data_comp} compares the predicted and observed cumulative distributions of projected normalized offsets $R/R_{\rm half}$ for the full sample of 70 hosts. Without imposing any host-association selection (left panel), the four natal-kick prescriptions broadly span the observed distribution, although their predictions diverge at larger offsets. The AsymEj, Linear, and Low-Max prescriptions produce relatively concentrated distributions, whereas the Hobbs-Max models predict a more extended population, with a substantial tail beyond $\simeq10\,R_{\rm half}$. This difference is consistent with the broader distribution of natal kicks attained by surviving DNS systems under the Hobbs-Max prescription (Figure~\ref{fig:natal_kick_distributions}).

The comparison also depends appreciably on the positional uncertainties of the observed SGRBs, which we incorporate into the simulated offsets. For 15 of the 69 hosts with reported uncertainties, the positional uncertainty exceeds the measured offset itself. Consequently, even populations with relatively small intrinsic offsets can produce much broader apparent distributions. For instance, the median $R/R_{\rm half}$ of the AsymEj population increases from approximately $1.2$ to $2.6$ after accounting for these uncertainties. As we show in the following sections, the intrinsic offsets of the moderate-kick populations are considerably smaller than their comparison with the observed distribution might suggest.

The observed sample is further shaped by the criteria used to identify SGRB hosts. We apply $P_{\rm cc}\leq0.20$ to the simulated mergers, corresponding to the upper association threshold of the observed sample. As shown in the right panel, this preferentially removes large-offset mergers, substantially reducing the extended tail of the Hobbs-Max population. Its median $R/R_{\rm half}$ decreases from approximately $4.6$ to $3.0$, closely matching the observed value of $3.1$. The moderate-kick populations, in contrast, already produce smaller offsets before selection, and the additional cut shifts their distributions further toward the host centers. The host-wise KS test gives the highest $p$-value for the strong-kick prescription ($p_{\rm KS}=0.55$), compared with $0.064$--$0.25$ for the moderate-kick prescriptions. Thus, although none of the four prescriptions is rejected at the $5\%$ significance level, the strong-kick prescription provides the closest agreement with the full observed distribution under our fiducial galaxy model. This contrasts with its limited agreement with the observed Galactic DNS orbital periods and eccentricities, as well as its substantially underpredicted merger rates~\citep{Chattaraj:2025rig}.

Note that the combined sample is dominated by late-type galaxies, whose gravitational potentials and progenitor birth environments differ from those of early-type hosts. We next examine whether the agreement extends to the different host morphologies. Figure~\ref{fig:offset_morphology} compares the observed and predicted offset distributions for the 58 late-type and 12 early-type hosts, using the same treatment of positional uncertainties and host-association selection. For late-type galaxies (left panel), all four natal-kick prescriptions reproduce the observed distribution at $R\lesssim3R_{\rm half}$, where 25 of the 27 observed bursts belong to the Gold sample. At larger separations, where Silver and Bronze associations account for 20 of the 31 bursts, the differences between the prescriptions become more apparent. The AsymEj and Low-Max populations predict fewer mergers at intermediate offsets, particularly around $3$--$10R_{\rm half}$, whereas Hobbs-Max follows the observed distribution more closely. For instance, approximately $33\%$ of the observed bursts lie beyond $5R_{\rm half}$, compared with $21$--$22\%$ for Linear, AsymEj and Low-Max, and $29\%$ for Hobbs-Max. Beyond $\simeq10R_{\rm half}$, the predicted distributions converge again, largely because the $P_{\rm cc}$ selection removes the most distant simulated mergers.

The early-type hosts (right panel) present a somewhat different picture. Half of these 12 hosts belong to the Silver or Bronze samples, including four bursts with reported offsets of $\simeq10$--$35\,R_{\rm half}$. The observed distribution also contains a comparatively large fraction of bursts within $R_{\rm half}$, producing a broader separation between its low- and high-offset populations than predicted by any of the kick prescriptions. In particular, approximately one-third of the observed bursts lie beyond $10\,R_{\rm half}$, compared with $8$--$17\%$ of the simulated mergers after selection. While none of the four prescriptions reproduce the extended tail, they are not rejected by the host-wise KS test. The small early-type host sample leaves considerable uncertainty, with all kick models lying close to the observational uncertainty band.

To examine whether the apparent preference for strong kicks is driven by the less certain host associations, we repeat the comparison for the Gold sample, applying $P_{\rm cc}\leq0.02$ to the simulated mergers. Among the 42 Gold hosts, all four kick prescriptions are consistent with the observed offsets. The moderate-kick prescriptions yield a better match, with $p_{\rm KS}=0.88$--$0.95$, compared with $0.60$ for the strong-kick prescription. Nevertheless, the stringent Gold criterion preferentially removes large-offset mergers, where the kick prescriptions differ most, limiting the ability of this sample to distinguish between them.

The corresponding intrinsic distributions, before accounting for positional uncertainties or host-association selection, are shown in Figures~\ref{fig:offset_morphology_intrinsic} and~\ref{fig:offset_morphology_intrinsic_gold} of Appendix~\ref{appsec:intrinsic_morphology}. They reveal considerably smaller offsets for the moderate-kick populations, which agree more closely with the concentrated Gold sample than with the extended offsets of the full sample. Thus, the larger offsets reported among Silver and Bronze associations largely drive the closer agreement of the strong-kick prescription with the full observed distribution, although the moderate-kick populations remain statistically consistent with the observations. Hence, interpreting these offsets as evidence for stronger natal kicks requires caution. The observed offsets depend on the adopted host associations, particularly when a brighter galaxy at a larger separation is favored over a fainter, closer candidate~\citep{Fong:2022mkv}. Moreover, the predicted offsets depend on the assumed spatial distribution of DNS progenitors, with more extended birth locations potentially producing large-offset mergers even under moderate kicks, as we explore in Section~\ref{subsec:galaxy_models}.


\subsection{Natal kicks, galactic migration, and merger delay times}
\label{subsec:kick_migration}

The preceding comparisons reveal substantial differences between the offset distributions predicted by the natal-kick prescriptions, although these become less apparent once host-association selection is imposed. To understand the physical origin of these differences, we now examine how far DNS systems migrate from their birth locations, whether they escape their host galaxies, and how their merger delay times influence the final offsets. We begin with the intrinsic projected merger locations, without accounting for host-specific positional uncertainties or host-association selection, weighting each population by the star-formation history of its host. We then turn to the intrinsic delay-time distributions from \texttt{POSYDON}, where the effects of binary evolution can be examined independently of the host star-formation histories.

\subsubsection{Migration through the host potential}
\label{subsubsec:migration}

\begin{figure}
    \centering
    \includegraphics[width=0.85\columnwidth, trim={0.4cm 0.4cm 0.4cm 0.4cm}, clip]{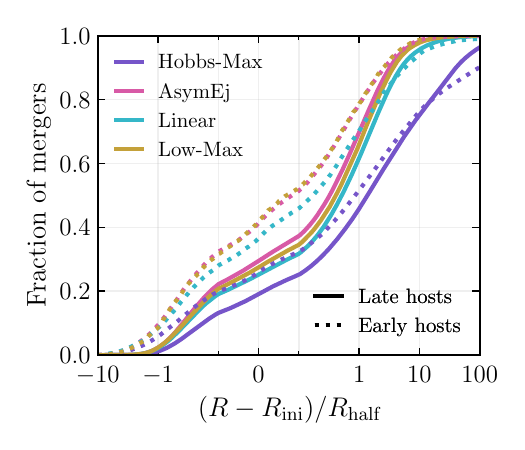}
    \caption{
    Cumulative distributions of the change in projected galactocentric radius between birth and merger, $(R-R_{\rm ini})/R_{\rm half}$, for 58 late-type (solid) and 12 early-type (dotted) hosts. Positive and negative values correspond to outward and inward radial migration, respectively.
    }
    \label{fig:binary_radial_migration}
\end{figure}

The four kick prescriptions begin with nearly indistinguishable initial offset distributions, but reach different galactocentric offsets by merger. In late-type hosts, the median projected birth offset is $0.74$--$0.77\,R_{\rm half}$ across all four prescriptions, so the differences in their final offsets arise primarily from how far the binaries migrate. Figure~\ref{fig:binary_radial_migration} shows that Hobbs-Max binaries undergo a median outward shift of $1.38\,R_{\rm half}$, compared with $0.33$--$0.52\,R_{\rm half}$ for AsymEj, Low-Max, and Linear. The contrast is even greater for large displacements: $33\%$ of Hobbs-Max binaries move outward by more than $5\,R_{\rm half}$, whereas only $5$--$10\%$ of the moderate-kick populations do so. As we discuss in Section~\ref{subsubsec:escape_assoc}, these populations also differ in whether their large-offset mergers remain gravitationally bound to their hosts.

In early-type hosts, binary migration is shaped by both the deeper gravitational potential and the orbital motions of the progenitors. Binaries in disks begin on nearly circular orbits, whereas those in spheroidal hosts inherit isotropic stellar velocities and occupy a broad range of eccentric orbits around the galactic center. Their galactocentric radii can vary even in the absence of strong kicks, with binaries potentially merging closer to the galactic center simply because they are at a different phase of their orbits. This helps explain why $41$--$42\%$ of AsymEj and Low-Max binaries in early-type hosts have negative displacements, compared with $28$--$30\%$ in late-type galaxies. Their median change in projected offset is also smaller, at $0.07$--$0.08\,R_{\rm half}$ compared with $0.33$--$0.41\,R_{\rm half}$, consistent with the deeper potentials restricting the migration caused by natal kicks.


\subsubsection{Escape from host galaxies and host-association selection}
\label{subsubsec:escape_assoc}

\begin{figure}
    \centering
    \includegraphics[width=0.85\columnwidth, trim={0.4cm 0.4cm 0.4cm 0.4cm}, clip]{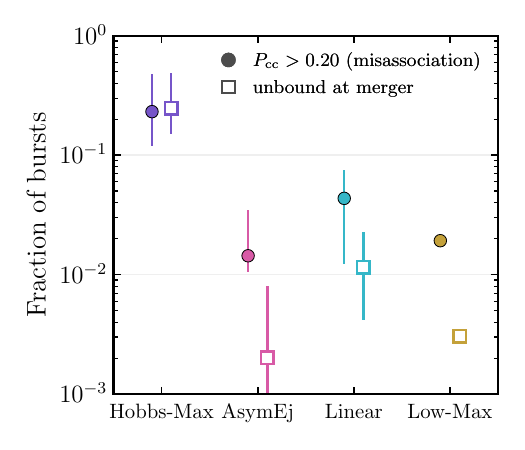}
    \caption{Fractions of simulated DNS mergers that are gravitationally unbound from their hosts (open squares) or have $P_{\rm cc}>0.20$ for their true hosts (filled circles). We call the latter potential misassociations, since their true hosts would fail the adopted association criterion, leaving the bursts either without an identified host or potentially associated with another galaxy. Results include all 70 hosts under the fiducial galaxy model. Markers show the median across the population-synthesis models within each natal-kick family, with vertical bars spanning their model-to-model variation. No model-to-model variation is shown for Low-Max, which contains only one population model.
    }
    \label{fig:association_escape_fractions}
\end{figure}

The larger offsets produced by Hobbs-Max include a substantial population of binaries that become gravitationally unbound from their host galaxies. As shown in Figure~\ref{fig:association_escape_fractions}, approximately $25\%$ of Hobbs-Max mergers are unbound, compared with only $0.2$--$1.1\%$ for the moderate-kick populations. Here, a binary is classified as unbound if its systemic velocity magnitude following the second SN exceeds the local escape speed. The difference is similarly apparent among mergers occurring beyond $5\,R_{\rm half}$. In late-type hosts, $51\%$ of such large-offset Hobbs-Max mergers are unbound, compared with only $3$--$9\%$ under moderate kicks. The corresponding fractions in early-type hosts are $29\%$ and $0.5$--$5\%$, respectively. Thus, while moderate kicks produce their large-offset mergers predominantly through bound orbital motion, stronger kicks allow a substantial fraction of binaries to escape the host potential altogether.

These differences also affect whether the true host galaxy would be identified observationally. Approximately $23\%$ of Hobbs-Max mergers have $P_{\rm cc}>0.20$ for their true hosts, compared with only $1.4$--$4.3\%$ for the moderate-kick populations. Such bursts may be incorrectly associated with another galaxy, remain inconclusive when no convincing association can be established, or be classified as hostless if no plausible host is detected. However, note that not all such mergers are necessarily unbound: an escaping binary may merge before traveling far from its birth galaxy, while a bound binary can reach large projected separations along its orbit.

These predicted fractions can be compared with observational studies of SGRB host associations. \citet{Fong:2022mkv} classified 6 of 90 bursts ($6.7\%$) as inconclusive and estimated that up to $\simeq7\%$ of their conclusive host associations could be incorrect. Together, these suggest that up to approximately $13\%$ of their sample may have inconclusive or potentially incorrect host identifications. This is below the $23\%$ of Hobbs-Max mergers whose true hosts fail our $P_{\rm cc}\leq0.20$ criterion, whereas the moderate-kick populations predict considerably smaller fractions of $1.4$--$4.3\%$. Using a stricter association threshold of $P_{\rm cc}\leq0.10$, \citet{OConnor:2022lpb} classified 20 of 72 bursts ($28\%$) as observationally hostless. At this threshold, our predicted association-failure fraction also rises to $28\%$ for Hobbs-Max, compared with $3.3$--$7.3\%$ for the moderate-kick families. These predictions are also subject to the relatively small number of distinct merging DNSs in the Hobbs-Max populations, whose sampling uncertainties we examine in Appendix~\ref{appsubsec:sampling_uncertainties}.

These comparisons should be interpreted in light of uncertainties in host identification and observational selection. A low $P_{\rm cc}$ does not necessarily imply a physically plausible host association, as demonstrated by \citet{Mandel:2025czp}, who questioned some Gold associations based on the maximum offsets attainable by DNSs escaping massive galaxies. Furthermore, the true hosts of some SGRBs may be too faint to detect, whereas our calculations assess only whether the true host satisfies the adopted association criterion, without modeling competing galaxies or their detectability. The observed sample may also be biased against large-offset events: afterglow identification and host follow-up may favor bursts near known galaxies, while mergers in low-density circumgalactic
environments may produce fainter afterglows that are more
difficult to detect and localize \citep{2010ApJ...722.1946B,2026ApJ..1000...12C}.
Such selection effects are not captured by our $P_{\rm cc}$ criterion and could suppress the observed large-offset population. The predicted association-failure fractions also depend on the adopted galactic potentials and progenitor birth distributions, whose effects we examine in Section~\ref{subsec:galaxy_models}.


\subsubsection{Binary evolution and the high-kick offset tail}
\label{subsubsec:binary_recoil}

Although all nine Hobbs-Max populations adopt the same natal-kick prescription, their predicted merger offsets and escape fractions vary substantially. The fraction of unbound mergers ranges from $15$--$47\%$, while the fraction occurring beyond $5\,R_{\rm half}$ varies from $23$--$57\%$. These differences reflect the varying SN and CE prescriptions across the 25 \texttt{POSYDON} models. For example, even with the same two-phase CE treatment and Hobbs-Max kick prescription, adopting S16 or PS20 gives median intrinsic merger offsets of $2.0\,R_{\rm half}$ and $9.5\,R_{\rm half}$, respectively, while F12d and F12r give $1.6\,R_{\rm half}$ and $3.2\,R_{\rm half}$. In contrast, the corresponding AsymEj models exhibit a much narrower range of $1.16$--$1.36\,R_{\rm half}$. Although the precise differences between individual Hobbs-Max models are subject to finite-sample uncertainties (Appendix~\ref{appsubsec:sampling_uncertainties}), the variation among populations adopting identical natal-kick prescriptions demonstrates the importance of the preceding binary evolution in shaping the offset
distribution. Thus, we examine how the different evolutionary pathways determine which binaries survive the two SNe and the systemic recoils they subsequently acquire.
 
In the dominant DNS formation channel identified by \citet{Chattaraj:2025rig}, the initially more massive star undergoes the first SN while its hydrogen-rich companion remains relatively distant. The secondary subsequently expands and engulfs the first-born NS, initiating a CE in which the secondary loses its hydrogen-rich envelope and the orbit shrinks considerably  \citep[see also][]{2017ApJ...846..170T}. The difficulty under strong natal kicks is that the binary must survive SN1 before this orbital tightening can occur. In the standard channel, typical separations at SN1 are $\simeq500$--$1300\,R_\odot$, corresponding to orbital velocities of only tens of $\mathrm{km\,s^{-1}}$. A natal kick of several hundred $\mathrm{km\,s^{-1}}$ can readily disrupt the binary before it reaches the subsequent CE phase~\citep{Kalogera:1996rm}.

A different pathway becomes important where CE evolution occurs before the first SN. This predominantly involves a double-core CE, in which both stars evolve off the main sequence at similar times and contribute to the common envelope. The resulting orbital shrinkage leaves the binary much more compact, with typical separations of $\simeq6$--$12\,R_\odot$ at the first SN. Because the orbital velocities are now hundreds of $\mathrm{km\,s^{-1}}$, rather than tens, these binaries are more likely to remain bound following a strong natal kick. Although pre-SN1 CE evolution contributes only $\simeq2.6\%$ of DNSs across the full set of 25 \texttt{POSYDON} models, it accounts for approximately $30\%$ of merging DNSs following the Hobbs-Max prescription. However, the occurrence and survival of double-core CE systems depend sensitively on uncertain stellar-evolution and CE prescriptions, particularly the assumed stellar radii and envelope-ejection physics~\citep{2013A&ARv..21...59I}. Indeed, \citet{Chattaraj:2025rig} find that this channel contributes $\lesssim2\%$ of their DNS populations, compared with $\simeq20\%$ in the models of \citet{Vigna-Gomez:2018dza}. Nevertheless, the enhanced contribution of pre-SN1 CE systems in our Hobbs-Max populations illustrates how strong kicks can preferentially select binaries that underwent orbital tightening before the first SN, altering the relative importance of different evolutionary pathways.

This selection has further consequences for the second SN. In the standard pathway, the post-SN1 CE typically leaves a helium star of $\simeq3\,M_\odot$. As this star evolves, it undergoes further stripping through stable Case BB mass transfer onto the first-born NS, reducing its mass to $\simeq1.7$--$2.0\,M_\odot$ before collapse. The second SN consequently removes relatively little mass, typically $\simeq0.5$--$0.7\,M_\odot$. In contrast, the secondary in the pre-SN1 CE pathway has already lost its hydrogen envelope by the time the first NS forms. Hence, it avoids the later CE, although it may still undergo mass transfer onto the NS. Depending on the extent of this interaction, some helium stars retain substantially more mass, reaching SN2 with $\simeq4$--$6\,M_\odot$ and losing several solar masses during the explosion.

The two Hobbs-Max models with particularly large SN2 mass losses illustrate how this can arise through different evolutionary histories. Under PS20 with two-phase CE evolution, approximately $48\%$ of merging DNSs follow a pre-SN1 CE pathway without subsequent post-SN1 mass transfer onto the first-born NS, leaving helium stars with a median mass of $\simeq5.1\,M_\odot$ at collapse. Under F12d with one-phase CE evolution, a substantial fraction instead undergo further mass transfer after SN1, but some secondaries remain relatively massive: approximately $28\%$ of merging DNSs follow this pathway, with helium star masses around $3.9\,M_\odot$ at SN2. The detailed channel compositions and their dependence on the model prescriptions are presented in Appendix~\ref{app:channel_census}. The larger mass loss at SN2 can contribute to a greater systemic recoil of the surviving DNS. Both sudden mass loss and natal kicks alter the binary's center-of-mass motion: the former through the Blaauw mechanism, and the latter through the momentum imparted to the newly formed NS. Across the nine Hobbs-Max models, larger median SN2 mass losses are associated with greater unbound fractions (Spearman $\rho_{\rm S}\simeq0.82$).  Observationally, the mass of the second-born NS correlates with orbital eccentricity in Galactic DNSs \citep{2017ApJ...846..170T, 2026arXiv260629146C}, consistent with SN2 mass loss and natal kicks shaping the post-SN orbit. The PS20 model with two-phase CE evolution and the F12d model with one-phase evolution each lose approximately $3.2\,M_\odot$ and $2.0\,M_\odot$ at SN2, respectively, with unbound fractions of $47\%$ and $37\%$, respectively. Other Hobbs-Max models typically lose $\simeq0.5$--$1.0\,M_\odot$, with unbound fractions of $15$--$33\%$.

Importantly, the resulting recoil is not determined by mass loss alone. Among surviving merging Hobbs-Max DNSs, SNe with mass losses exceeding $3\,M_\odot$ produce a median change in systemic velocity of $\simeq310\,\mathrm{km\,s^{-1}}$, compared with only $\simeq40\,\mathrm{km\,s^{-1}}$ for SNe losing less than $0.5\,M_\odot$. The former also receive substantially larger natal kicks. This correlation is partly shaped by binary survival: for an initially circular orbit, losing more than half the total pre-SN binary mass would unbind the system in the absence of a natal kick. However, a kick directed against the exploding star's orbital motion can reduce the relative velocity sufficiently to keep the binary bound despite the substantial mass loss~\citep{Kalogera:1996rm}. Consistent with this, every surviving Hobbs-Max DNS that loses more than half its pre-SN binary mass receives a kick with a component opposing the exploding star's orbital motion (Appendix~\ref{appsubsec:kick_angle}). In Appendix~\ref{app:channel_census}, we examine this selection effect in greater detail, alongside the connections between evolutionary channels, SN2 mass loss, and the systemic recoils of the surviving binaries.

Finally, a large systemic recoil does not necessarily translate into a large merger offset. Even a binary that becomes unbound must survive long enough to travel far from its host. Among the Hobbs-Max models, the fraction of mergers beyond $5\,R_{\rm half}$ correlates more strongly with the fraction of binaries that are both unbound and have delay times exceeding $0.1\,{\rm Gyr}$ (Spearman $\rho_{\rm S}\simeq0.92$) than with the unbound fraction alone ($\rho_{\rm S}\simeq0.82$). Hence, the time available for migration is as important as the systemic recoil in determining whether escaping binaries contribute to the large-offset population. We examine this dependence through the merger delay-time distributions in the following subsection.


\subsubsection{Merger delay times and large offsets}
\label{subsubsec:delay_offsets}

The time available for migration is determined by the binary's formation-to-merger delay, $t_d$, whose GW inspiral component depends sensitively on the orbital configuration established by the two SNe. Natal kicks affect both the systemic recoil and the post-SN orbital separation and eccentricity, potentially shortening or lengthening the inspiral time~\citep{Chaurasia:2005aq,Andrews:2019ome}. Consequently, even binaries receiving comparable systemic recoils can have substantially different merger delays.

\begin{figure}
    \centering
    \includegraphics[width=0.85\columnwidth, trim={0.4cm 0.4cm 0.4cm 0.4cm}, clip]
    {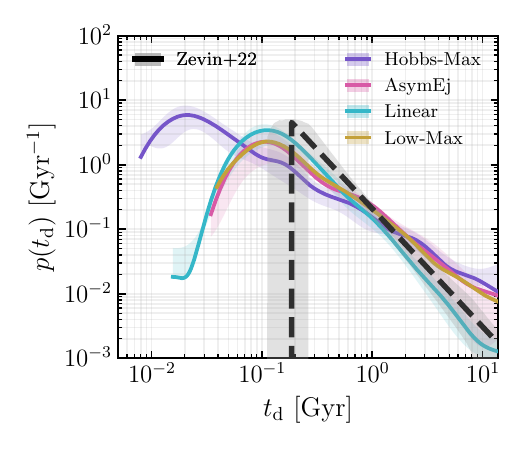}
    \caption{
    Intrinsic merger delay-time distributions of the four natal-kick families, compared with the power-law DTD inferred by \citet{Zevin:2022dbo}. Colored curves show the equal-weight mean across the constituent \texttt{POSYDON} models, with shaded regions indicating their $1\sigma$-equivalent range. The black dashed curve corresponds to the reported values $\alpha=-1.83$ and $t_{\min}=184\,{\rm Myr}$, while the gray region
    shows the $90\%$ posterior predictive interval. The simulated distributions are normalized over $10^{-3}\leq t_d/{\rm Gyr}\leq13.8$.
    }
    \label{fig:dtd_comparison}
\end{figure}

Figure~\ref{fig:dtd_comparison} compares the intrinsic DTDs from \texttt{POSYDON} simulations with the observational inference of \citet{Zevin:2022dbo} using the same SGRB host catalog. The corresponding cumulative distributions are presented in Appendix~\ref{app:dtd}. The most apparent difference occurs at short delays. Hobbs-Max produces a prominent population of prompt mergers, with approximately $28\%$ occurring within $100\,{\rm Myr}$, compared with $8$--$13\%$ for the remaining kick prescriptions. The observationally inferred power-law distribution, in contrast, has a minimum delay of $t_{\min}=184^{+67}_{-79}\,{\rm Myr}$ \citep{Zevin:2022dbo}. However, nonparametric analysis of the same catalog finds that shorter delays remain poorly constrained~\citep{Khadkikar:2026saz}, allowing for prompt-merger populations such as those predicted by our models. An independent analysis of the SGRB population by \citet{Pracchia:2026kje} also favors sub-Gyr average merger delay times across different DTD and SGRB luminosity function models. Conversely, \citet{Foley:2026duk}
found that the population of DNS mergers observed by GW detectors favors substantially longer minimum delay times than those inferred from SGRBs and Galactic DNSs.

The larger fraction of prompt mergers under Hobbs-Max is consistent with the broader range of post-SN orbital configurations accessible under strong kicks. While most kicks do not tighten the orbit, a kick in a favorable direction can substantially reduce the orbital angular momentum, producing a rapidly merging DNS that would otherwise have had a much longer inspiral time
\citep{Beniamini:2016hoq}. Despite its larger prompt-merger fraction, however, Hobbs-Max produces far fewer mergers per unit stellar mass formed than the other kick prescriptions
(Appendix~\ref{app:dtd}), as relatively few progenitor binaries survive both SNe under strong kicks.

The differences between kick distributions persist at longer delays. Between $1$ and $10\,{\rm Gyr}$, the Hobbs-Max, AsymEj, and Low-Max distributions have approximate power-law slopes of $-1.05$, $-1.38$, and $-1.35$, respectively, shallower than the inferred slope of $\alpha=-1.83$ by \citet{Zevin:2022dbo}. Consequently, only $62$--$66\%$ of these populations merge within $1\,{\rm Gyr}$, compared with approximately $80\%$ for the observational inference (cf. Figure~\ref{fig:dtd_appendix}). Linear, on the other hand, reproduces the long-delay slope most closely, with $\alpha\simeq-2.01$ and $86\%$ of mergers occurring within $1\,{\rm Gyr}$. Nevertheless, approximately $13\%$ of Linear mergers occur within $100\,{\rm Myr}$. More generally, none of the simulated DTDs follows a single power law over the full range of merger times, with their shapes reflecting the different orbital configurations and evolutionary histories of the binaries~\citep{Chattaraj:2026nmm}.

The binary evolution preceding the second SN plays an important role in shaping these distributions. This interaction largely determines the separation $(a)$ of the surviving binary, to which the subsequent GW inspiral time is highly sensitive ($t_{\rm insp}\propto a^4$ for fixed component masses and eccentricity). The outcome depends on the CE efficiency parameter, $\alpha_{\rm CE}$, which specifies the fraction of the released orbital energy available for envelope ejection, and the adopted core--envelope boundary, defined by the hydrogen mass fraction $X_{\rm H}$ at the boundary. A smaller $X_{\rm H}$ corresponds to a deeper boundary, with more material included in the envelope to be ejected. For the matched S16--AsymEj models with $\alpha_{\rm CE}=1$ and $X_{\rm H}=0.3$, the minimum surviving post-CE separation increases from approximately $1.3\,R_\odot$ under 2PMT to $2\,R_\odot$ under 1P, removing the most compact systems and their short merger delays. Consequently, the median intrinsic delay increases from $0.35\,{\rm Gyr}$ under 2PMT to $1.08\,{\rm Gyr}$ under 2PWL and $1.52\,{\rm Gyr}$ under 1P. For models where the core boundaries are deeper ($X_{\rm H}\leq0.1$), the residual layer is much smaller, and the three treatments produce more similar DTDs.

The CE efficiency and core-boundary definition also determine which progenitors survive envelope ejection in the first place. In nearly all our models, merging DNSs formed through the standard channel originate from systems whose donor still has a helium core when it enters the CE. For $\alpha_{\rm CE}=1$ and $X_{\rm H}=0.3$, these binaries typically begin the CE at relatively large separations, with medians of $\simeq600$--$900\,R_\odot$. With $\alpha_{\rm CE}\geq3$ and $X_{\rm H}\leq0.1$, binaries entering the CE at much smaller separations ($\simeq200$--$550\,R_\odot$) can also survive. Many emerge with separations of only $\simeq1.3$--$3\,R_\odot$, leading to shorter GW inspiral times. The resulting populations contain more prompt mergers and fewer long-lived binaries, explaining their steeper DTDs at late times.

The strong dependence on CE evolution also helps explain why the Linear family most closely reproduces the long-delay slope inferred by \citet{Zevin:2022dbo}. All four Linear models adopt $\alpha_{\rm CE}\geq3$ and $X_{\rm H}\leq0.1$, allowing more compact progenitor binaries to survive the CE and subsequently merge on shorter timescales. This is illustrated by MODEL13 (AsymEj) and MODEL14 (Linear), which share the same binary-evolution parameters and differ only in their natal-kick prescriptions. Despite this difference, they have nearly identical median delays ($0.18$ and $0.17\,{\rm Gyr}$) and similarly steep long-delay slopes ($-2.8$ and $-2.4$). Their close agreement indicates that these DTD features are strongly influenced by the orbital separations established during CE evolution, rather than being unique to the Linear kick prescription.

\begin{figure}
    \centering
    \includegraphics[width=0.85\columnwidth, trim={0.4cm 0.4cm 0.4cm 0.4cm}, clip]
    {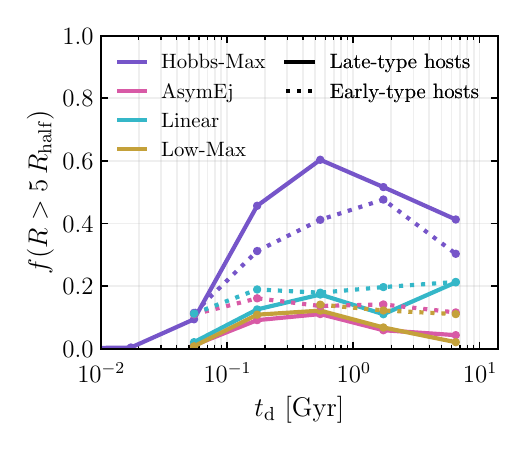}
    \caption{
    Fraction of simulated DNS mergers occurring beyond $5\,R_{\rm half}$ as a function of merger delay time, $t_d$, for late-type (solid; 58 hosts) and early-type (dotted; 12 hosts) galaxies. For each delay-time bin, the fraction is calculated among all mergers in that bin, with the number beyond $5\,R_{\rm half}$ divided by the total number of mergers. The bin edges are $t_d=\{0.01,0.03,0.1,0.3,1,3,14\}\,{\rm Gyr}$, with points plotted at their geometric centers. Offsets are evaluated for the fiducial galaxy model, with host-specific star-formation history weighting. Curves show the mean across models within each natal-kick family.
    }
    \label{fig:tail_fraction_delay}
\end{figure}

\begin{figure*}
    \centering
    \includegraphics[width=0.85\linewidth, trim={0.4cm 0.4cm 0.4cm 0.4cm}, clip]
    {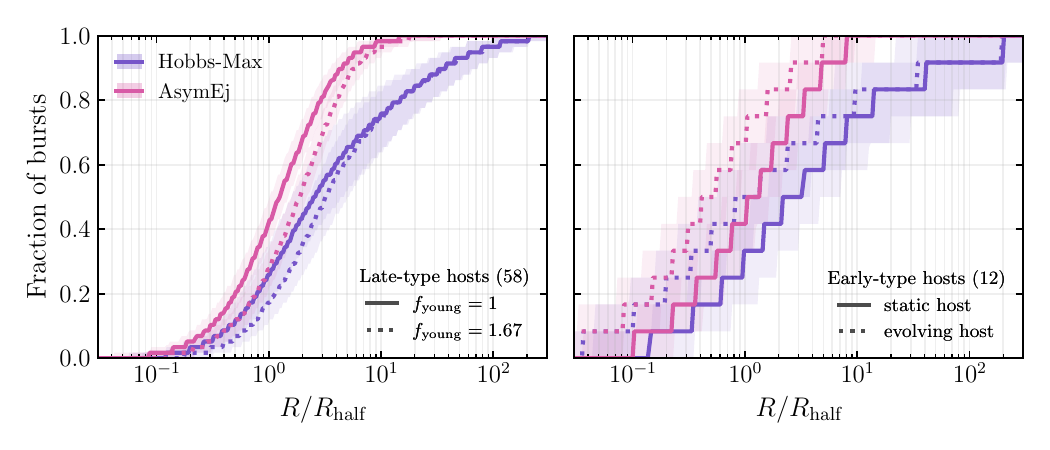}
    \caption{
    Dependence of the intrinsic projected offset distributions, normalized by the observed host half-light radius, on the adopted galaxy model. Left: late-type hosts (58), comparing progenitor birth distributions with $f_{\rm young}=1$ (solid) and $f_{\rm young}=1.67$ (dotted). Right: early-type hosts (12), comparing static (solid) and evolving (dotted) host potentials. Results are shown for the Hobbs-Max and AsymEj natal-kick families, with all other assumptions fixed to the fiducial model. Each curve is the median empirical cumulative distribution across realizations, and the shaded regions indicate the $1\sigma$-equivalent range across realizations.
    }
    \label{fig:galaxy_effects}
\end{figure*}

Figure~\ref{fig:tail_fraction_delay} shows how merger delay times influence the fraction of binaries reaching large galactocentric offsets, accounting for the star-formation histories of the 70 host galaxies. For Hobbs-Max, the shortest-lived binaries often receive the strongest kicks, which can leave them on highly eccentric orbits that merge rapidly. Among mergers in late-type hosts with $t_d<30\,{\rm Myr}$, the median systemic velocity is approximately $350\,{\rm km\,s^{-1}}$, and $59\%$ are gravitationally unbound, yet fewer than $1\%$ reach $5\,R_{\rm half}$ before merging. At longer delays, the composition of the surviving DNS population changes. Lightly stripped binaries from the standard evolutionary channel typically form tight, nearly circular DNSs whose mergers are concentrated around $0.1$--$0.3\,{\rm Gyr}$. Systems with more massive SN2 progenitors, in contrast, have a broader range of post-SN orbits and merger times. Their contribution increases from $28\%$ at $0.1$--$0.3\,{\rm Gyr}$ to $44\%$ at $0.3$--$1\,{\rm Gyr}$, raising the fraction of unbound binaries from $20\%$ to $31\%$. Consequently, the fraction of Hobbs-Max mergers beyond $5\,R_{\rm half}$ rises from approximately $10\%$ at $0.03$--$0.1\,{\rm Gyr}$ to $60\%$ at $0.3$--$1\,{\rm Gyr}$.

Beyond $\simeq1\,{\rm Gyr}$, the decline in the large-offset fraction is driven mainly by the host galaxies contributing to each delay bin. Since mergers observed at a given epoch must originate from stars formed a time $t_d$ earlier, the host-specific star-formation histories favor long-delay mergers in galaxies with substantial past star formation. In our late-type sample, these are predominantly more massive galaxies, with deeper gravitational potentials (median $v_{\rm esc}\simeq380$ versus $280\,{\rm km\,s^{-1}}$) and larger $R_{\rm half}$ ($4.9$ versus $3.3\,{\rm kpc}$) than the hosts contributing at $0.3$--$1\,{\rm Gyr}$. Consequently, binaries with similar systemic velocities are less likely to escape these galaxies or reach $5\,R_{\rm half}$.

Binaries following moderate-kick prescriptions behave differently because very few binaries escape their host potentials. Their merger locations are governed primarily by bound galactocentric motion, for which additional inspiral time does not necessarily produce larger offsets. Accordingly, the fraction of late-type AsymEj and Low-Max mergers beyond $5\,R_{\rm half}$ remains below $\simeq12\%$ across the delay intervals in Figure~\ref{fig:tail_fraction_delay}. The limited growth of offsets among bound binaries also explains why changes in binary evolution can substantially alter the DTD without producing comparable changes in the merger offsets. For the matched S16--AsymEj models discussed above, changing the CE treatment from 2PMT to 1P increases the median intrinsic delay from $0.35$ to $1.52\,{\rm Gyr}$, while the median projected merger offset changes only from $1.16$ to $1.04\,R_{\rm half}$.

This coupling between systemic recoil and delay times also influences which binaries remain identifiable with their true hosts. Applying $P_{\rm cc}\leq0.20$ reduces the median host-weighted delay of Hobbs-Max mergers from $0.38$ to $0.21\,{\rm Gyr}$, as long-lived binaries reaching large offsets are preferentially excluded. The corresponding AsymEj median remains nearly unchanged at $\simeq0.54\,{\rm Gyr}$. How strongly this selection operates depends additionally on the galactic potential and the spatial distribution of DNS progenitors, which we examine next.


\subsection{Dependence on host-galaxy models}
\label{subsec:galaxy_models}

The preceding results are obtained for the fiducial galactic model, with static potential and $M_{\star}$-anchored halo scaling, but they will depend on how DNS progenitors are distributed within their hosts and the gravitational potentials through which they travel. Consequently, we examine three assumptions in our galaxy models: the spatial distribution of young stars, the evolution of host properties between binary formation and merger, and the inferred halo mass. Figure~\ref{fig:galaxy_effects} shows the two changes that have the largest effects on the offset distributions: a more extended progenitor distribution in late-type hosts and an evolving gravitational potential in early-type hosts. We show distributions for Hobbs-Max and AsymEj prescriptions to illustrate how these changes affect populations with different natal kicks.

In late-type galaxies, extending the progenitor birth distribution from $f_{\rm young}=1$ to $1.67$ increases the median offset from $1.25$ to $1.90\,R_{\rm half}$ for AsymEj, compared with $2.59$ to $3.30\,R_{\rm half}$ for Hobbs-Max (left panel of Figure~\ref{fig:galaxy_effects}). The greater sensitivity of AsymEj reflects its weaker systemic recoils, which leave merger
locations more closely tied to their birth radii. Indeed, among AsymEj mergers beyond $5\,R_{\rm half}$, the fraction born outside $2.5\,R_{\rm half}$ rises from $14\%$ to $44\%$. Importantly, the extended birth distribution also reverses the relative agreement with observed offsets for late-type hosts. The
moderate-kick prescriptions agree better with observations for $f_{\rm young}=1.67$ ($p_{\rm KS}\simeq0.4$--$0.7$, compared with $\simeq0.2$ for Hobbs-Max)
after host-association selection, in both static and evolving hosts. Without the $P_{\rm cc}$ selection, moderate kicks predict $29$--$34\%$ of mergers beyond $5\,R_{\rm half}$, close to the observed $33\%$, whereas Hobbs-Max predicts $52\%$. Thus, the observed offsets from late-type hosts are readily reproduced by moderate kicks with more extended birth distributions.

\begin{figure*}
    \centering
    \includegraphics[
        width=0.85\linewidth, trim={0.4cm 0.4cm 0.2cm 0.4cm},clip]{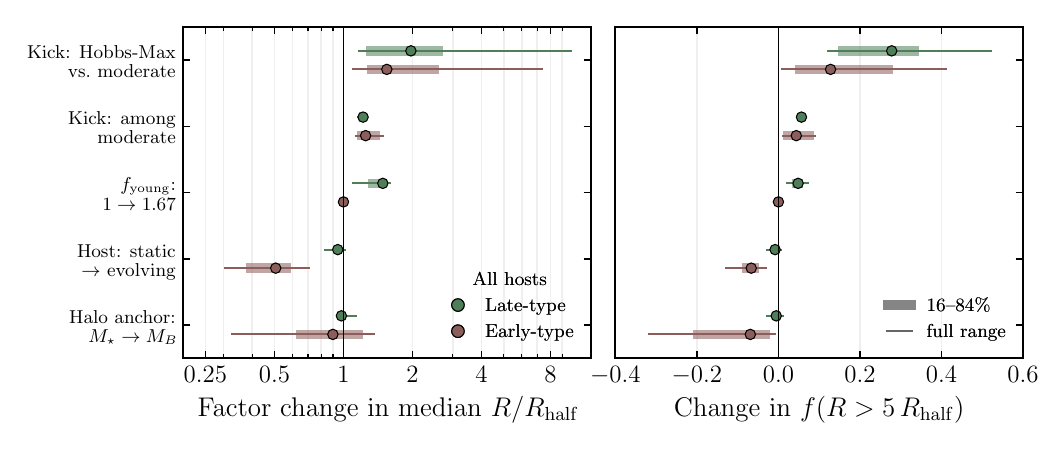}
    \caption{
    Sensitivity of the intrinsic projected merger offsets to binary population and galaxy-model assumptions for late-type (green; 58 hosts) and early-type (brown; 12 hosts) galaxies. The left panel shows the factor change in median $R/R_{\rm half}$, while the right shows the change in the fraction of mergers beyond $5\,R_{\rm half}$. The first row compares each Hobbs-Max model with the median of the 16 moderate-kick models under the same galaxy assumptions. The second shows the spread among the three moderate-kick prescriptions across eight galaxy models. The remaining rows compare the same binary population under galaxy models differing only in progenitor birth radii ($f_{\rm young}=1$ versus $1.67$), host evolution (static versus evolving), or halo normalization ($M_\star$ versus $M_B$). Points indicate the median across comparisons, thick bars the $16^{\rm th}$--$84^{\rm th}$ percentile range, and thin lines the full range. Results use true projected offsets of star-formation-history-weighted mergers, with equal host weighting and no positional-error convolution or host-association selection.
    }
    \label{fig:offset_sensitivity_budget}
\end{figure*}

The more extended birth distribution has a comparatively small effect on the predicted host-association and escape fractions. Across all kick prescriptions, the fraction of mergers with $P_{\rm cc}>0.20$ increases by only about one percentage point, while the unbound fractions remain nearly unchanged, particularly for moderate kicks. Thus, progenitors born farther from their galactic centers contribute more large-offset mergers without substantially increasing the number of binaries that escape their hosts. The predicted Gold fraction among associated bursts also decreases by $\simeq0.05$--$0.08$, moving closer to the observed fraction of $42/70$.

We also examine the sensitivity of our predictions to the assumed orientation of the progenitor binary's internal orbit in late-type hosts. Our fiducial model initially aligns the binary's orbital angular momentum with that of its galactocentric motion. To test this assumption, we repeat the fiducial calculation with isotropically distributed initial orbital orientations, keeping the birth positions, star-formation weights, and projection sightlines unchanged. Although this increases the vertical component of the systemic recoil and produces appreciably different individual trajectories, the population-level offset distributions remain nearly unchanged. Across all four kick prescriptions, the median projected offset changes by less than $3\%$, while the fraction of mergers beyond $5\,R_{\rm half}$, the unbound fractions, and the fraction with $P_{\rm cc}>0.20$ change by at most $0.005$. This insensitivity arises because the three-dimensional galactocentric merger radii remain nearly unchanged, despite the redistribution of trajectories relative to the disk plane. With isotropically sampled sightlines, these differences have little effect on the projected offset distributions. Thus, our population-level conclusions are robust to the assumed initial orbital orientation.

The situation differs in early-type galaxies, where the evolution of the host itself has a much stronger effect. Our fiducial calculation keeps the galactic potential fixed at its observed properties, whereas the evolving models account for changes in stellar mass, size, and halo mass between binary formation and merger. Because early-type hosts contain older stellar populations, many of their merging DNSs formed when their galaxies were considerably more compact. This places their progenitors at smaller physical radii than in a static model and changes the potentials through which they subsequently move. As a result, the median offsets decrease from $3.19$ to $1.34\,R_{\rm half}$ for Hobbs-Max and from $1.34$ to $0.55\,R_{\rm half}$ for AsymEj, as shown in the right panel of Figure~\ref{fig:galaxy_effects}. In contrast, allowing late-type hosts to evolve changes their median offsets by only about $5\%$, since their merging populations generally have shorter delays and disk sizes evolve less strongly with redshift in our assumed model. Thus, the early-type predictions are more sensitive to the treatment of galaxy evolution, although the small sample of 12 hosts limits how precisely this effect can be assessed.

Changing the halo mass inferred from host properties has comparatively little effect in late-type galaxies but matters more for strongly kicked binaries in early-type galaxies. Most progenitors are born where the stellar component contributes strongly to the gravitational potential, and moderate-kick binaries generally remain within these regions. The halo becomes more important for systems that travel to larger radii or acquire velocities close to the escape speed. Switching from $M_\star$ to $M_B$ can produce substantially deeper potentials. It reduces the Hobbs-Max fraction beyond $5\,R_{\rm half}$ from $34\%$ to $15\%$ in static hosts and from $26\%$ to $7\%$ in evolving hosts, while also reducing the fractions of escaping and potentially unassociated mergers. This suppression of the extended tail generally worsens agreement with the observed early-type offsets. The KS $p$-values decrease across all kick prescriptions for static hosts under the $M_B$ calibration. Hence, $M_\star$-anchored galaxy modeling provides better agreement with observations across kick prescriptions, although the comparison relies heavily on large-offset bursts with less confident host associations.

Despite these differences, the main distinction between the natal-kick families persists across all eight galaxy-model configurations. Hobbs-Max consistently produces substantially more escaping binaries and large-offset mergers than the moderate-kick families. Across the different galaxy assumptions, approximately $20$--$27\%$ of Hobbs-Max mergers are classified as unbound, and $20$--$24\%$ have $P_{\rm cc}>0.20$, compared with only a few percent for the moderate-kick populations. However, these intrinsic differences do not translate into a unique observational preference for strong natal kicks. In late-type galaxies, a more extended progenitor birth distribution allows moderate-kick populations to reproduce the observed large-offset tail without requiring substantially larger systemic recoils. In early-type galaxies, the halo normalization and host evolution also have considerable effects on the predicted offsets, although the small observed sample limits the corresponding constraints. Thus, while strong kicks can produce large offsets, interpreting the observed SGRB population requires accounting for progenitor birth locations and galactic evolution alongside binary evolution and host-association uncertainties.


\section{Discussion and Conclusions}
\label{sec:concl}

We have investigated the galactocentric offsets of DNS mergers to understand the origin of the large separations observed between SGRBs and their host galaxies. We use 25 DNS populations generated with \texttt{POSYDON}, spanning different prescriptions for CE evolution, SN explosions, and natal kicks, and evolve their trajectories through models of 70 observed SGRB hosts. We also vary the galactic potentials, including their halo masses and evolution with redshift, and the spatial distribution of binary birth locations. By comparing the predicted offsets with observations, accounting for positional uncertainties and host association selection, we investigate which aspects of binary evolution and host-galaxy structure are responsible for the observed offset distribution. We then trace the large-offset population to the evolutionary histories of the surviving binaries, their systemic recoils, merger delay times, and subsequent motion through their hosts.

Figure~\ref{fig:offset_sensitivity_budget} summarizes the relative importance of these modeling choices by comparing how changes in the binary populations and host-galaxy models affect the median projected merger offset and the fraction of mergers occurring beyond $5\,R_{\rm half}$. The first two comparisons show the differences between strong- and moderate-kick binaries and among the moderate-kick prescriptions, while the remaining comparisons isolate the effects of progenitor birth locations, host evolution, and halo normalization. These effects are evaluated separately for late- and early-type galaxies. The comparison reveals an important distinction between host morphologies: \emph{binary population assumptions have the greatest influence in late-type galaxies, whereas the treatment of the galactic potential and its evolution becomes comparably important in early-type hosts}. We discuss these differences alongside our main findings below.

\begin{enumerate}

    \item \textbf{The apparent preference for strong kicks at large offsets depends on the confidence of SGRB host associations.} Across our galaxy models, moderate-kick prescriptions provide the closest agreement with the offsets of bursts with the most confident (Gold) host identifications, whereas the larger offsets reported among Silver and Bronze associations are better reproduced by strong kicks. Although none of the kick families is statistically excluded by the full observed sample, this distinction is noteworthy because moderate-kick prescriptions are generally more consistent with Galactic DNS orbital properties and merger-rate estimates, whereas the Hobbs-Max models are disfavored by these independent constraints. If moderate kicks better represent the underlying DNS population, some of the largest reported offsets may instead arise from incorrect host associations, in which a brighter galaxy at a larger projected separation is favored over the true host. Thus, uncertainties in host identification remain central to interpreting the apparent preference for strong natal kicks.

    \item \textbf{Strong kicks produce substantially greater galactic migration and a larger population of escaping binaries.} Approximately $20$--$27\%$ of strongly kicked binaries are gravitationally unbound, compared with $\lesssim1.3\%$ under moderate kicks. In late-type hosts, strong kicks produce a median outward change in projected galactocentric radius of $1.38\,R_{\rm half}$, compared with $0.33$--$0.52\,R_{\rm half}$ for moderate kicks. Approximately $33\%$ of strongly kicked binaries move outward by more than $5\,R_{\rm half}$, compared with only $5$--$10\%$ under moderate kicks. In early-type hosts, deeper gravitational potentials restrict these excursions, with median outward changes of $0.87\,R_{\rm half}$ and $0.07$--$0.17\,R_{\rm half}$ for strong and moderate kicks, respectively. The extended offset population also depends on which binaries survive the SNe. Under Hobbs-Max, systems that underwent CE evolution before the first SN account for approximately $30\%$ of merging DNSs, compared with less than $1\%$ under moderate kicks. Some of these systems reach the second SN with relatively massive progenitors and acquire substantial systemic recoils. Consequently, the fraction escaping the host varies even among models adopting the same natal-kick prescription.

    \item \textbf{Large systemic recoils do not necessarily produce large merger offsets, as merger delay times and birth locations also govern how far binaries travel.} All four kick families predict substantial fractions of prompt mergers, with $8$--$28\%$ occurring within $100\,{\rm Myr}$. Consequently, even binaries that escape their hosts may merge before traveling far from their birth locations. At the same time, approximately $14$--$38\%$ of DNSs across the models have delays exceeding $1\,{\rm Gyr}$, but these longer lifetimes do not necessarily translate into larger offsets. Binaries that remain gravitationally bound follow galactocentric orbits, so their merger locations depend on the extent and phase of these orbits rather than simply on the elapsed time. Thus, the most extended offsets arise from the interplay between systemic recoil, merger delay time, and the host gravitational potential.

    \item \textbf{The importance of host-galaxy assumptions differs substantially between late- and early-type galaxies.} In late-type hosts, differences in binary evolution prescriptions remain the primary driver of the large-offset tail, but the progenitor birth distribution also has an appreciable effect. Increasing its radial extent by a factor of $1.67$ raises the median offsets of moderate-kick populations by approximately $50\%$, demonstrating that some large offsets can arise from progenitors experiencing moderate kicks but born relatively far from their galactic centers. In early-type hosts, the evolution of the galaxy becomes more important. Accounting for the smaller sizes of these galaxies at earlier epochs reduces their predicted median offsets by factors of $\simeq2$--$3$, while the adopted halo normalization can further modify the extended tail. These results show that host-galaxy modeling can significantly affect the predicted merger offset distributions and, consequently, the apparent preference for strong kicks by the high-offset SGRB observations.

\end{enumerate}

Our results extend those of \citet{Gaspari:2025wlx} by demonstrating the importance of uncertainties in the progenitor birth distributions, dark matter halo properties, and evolution of the host galaxies. In particular, while they suggested that the lack of galaxy evolution in their models could explain the underestimated offsets in some early-type hosts, we find that accounting for the smooth evolution of these galaxies generally reduces the predicted offsets. The sensitivity of merger offsets to both binary and galactic properties is also consistent with the controlled numerical experiments of \citet{Xu:2026pgu}, who demonstrated that similar offsets can arise from different combinations of SN mass loss, natal kicks, and galactic environments. By following the evolution of the progenitor binaries from the ZAMS, rather than parametrizing their properties immediately before SN2, we further demonstrate how these degeneracies arise from uncertainties in the evolutionary pathways of DNSs and how they affect both the merger offset distributions and merger efficiencies.

Taken together, these results show that the merger offsets of DNSs depend on the interplay between binary evolution and the galactic environments in which the binaries form and evolve. The natal-kick prescription is an important part of this picture, but its effect cannot be separated from the evolutionary pathways that determine which binaries survive, their systemic recoils, and their merger delay times. The predicted offsets also depend on the progenitors' birth locations and the structure and evolution of their host galaxies. Consequently, inferring a preferred natal-kick distribution from the observed SGRB offsets requires accounting for these uncertainties jointly, particularly since several of the underlying binary and galactic prescriptions remain poorly constrained.

Although we have explored a broad range of prescriptions for both, several important aspects of DNS formation and galaxy evolution remain outside the scope of our models. In particular, all 25 \texttt{POSYDON} populations considered here were evolved at solar metallicity. This provides a relevant reference point for SGRB hosts, whose inferred stellar metallicities span a broad range that includes near-solar values~\citep{Nugent:2022paq}. However, the integrated stellar metallicities of these hosts need not reflect the metallicities at which their DNS progenitors formed. Metallicity affects stellar expansion and wind mass loss, changing the evolutionary stage at which binaries enter CE evolution and the orbital configurations of the surviving systems. Recent \texttt{POSYDON} studies by \citet{Chattaraj:2026vte} show that while only the helium core CE channel produces merging DNSs at solar metallicity, the more evolved C/O-core channel also contributes at lower metallicities and becomes dominant at $Z\lesssim10^{-2}Z_\odot$. These channels produce different orbital configurations and delay-time distributions, with both contributing to mergers at intermediate metallicities. Such changes in the evolutionary pathways could also affect the systemic recoils and survival fractions of merging DNSs, and hence their subsequent migration through their host galaxies. However, whether these additional populations produce more extended offsets will depend on their systemic velocities, merger delay times, and the gravitational potentials of their hosts. Incorporating metallicity-dependent DNS populations together with the metallicity and star-formation histories of their host galaxies is an important direction for future work. Furthermore, the delayed-$\tau$ star-formation histories adopted here may not fully capture the formation histories of SGRB hosts. More flexible, nonparametric reconstructions can favor older stellar populations \citep{2019ApJ...877..140L}, which could change the relative weighting of DNS systems with different merger delay times and, consequently, their predicted offsets.

The strong-kick predictions should be interpreted with several qualifications. \citet{Disberg:2026gfy} showed that \citet{Hobbs:2005yx} systematically overestimated kick velocities in the original Maxwellian fit. Moreover, \citet{Chattaraj:2025rig} found that the Hobbs-Max populations are disfavored by Galactic DNS orbital properties and merger-rate estimates. Our results have an additional sensitivity to binary evolution: a substantial fraction of strongly-kicked systems undergo CE evolution before the first SN through a double-core CE. The occurrence and outcome of this pathway remain uncertain. These uncertainties can affect the relative contribution of the surviving evolutionary channels, their systemic recoils, and consequently the predicted merger offsets. Thus, our Hobbs-Max populations are best understood as strong-kick benchmarks that illustrate how natal kicks can select different evolutionary pathways and produce extended merger offsets, rather than as representative predictions for the observed DNS population.

The sensitivity of the predicted offsets to the galactic environment also warrants a closer examination of our host-galaxy assumptions. Following \citet{Gaspari:2025wlx}, we model star-forming hosts as disks and transitioning and quiescent hosts as spheroids. However, the star-formation classification of a galaxy does not uniquely determine its morphology or stellar kinematics. Our results show that the assumed birth distribution, halo mass, and evolution of the gravitational potential can substantially change the predicted offsets, particularly in early-type galaxies. More detailed, host-specific models informed by the observed stellar structure and kinematics are needed before drawing strong conclusions about preferred natal-kick prescriptions or binary formation channels. This is especially important for our early-type sample, which contains only 12 hosts. Moreover, our evolving host models assume smooth changes in stellar mass, size, and halo properties, together with the adopted star-formation histories. Real galaxies can undergo mergers, particularly over the long lifetimes relevant for DNS progenitors, which may substantially alter their gravitational potentials, stellar distributions, and star-formation histories. Such events could affect both where binaries form and the trajectories they follow before merger. Incorporating more realistic galaxy assembly histories, alongside improved host-association models that account for faint and competing galaxies, would provide a more complete connection between the intrinsic merger populations and the observed SGRB offsets.


\section*{Acknowledgments}
I.G. thanks Max Briel for his insightful feedback on the manuscript; Anya Nugent, Anarya Ray, and Aditya Vijaykumar for fruitful discussions; and Seth Gossage and Zepei Xing for their assistance with \texttt{POSYDON}. I.G. acknowledges support from the Network for Neutrinos, Nuclear Astrophysics, and Symmetries (N3AS) Collaboration, under NSF grant: PHY-2020275. M.Z. gratefully acknowledges funding from the Brinson Foundation in support of astrophysics research at the Adler Planetarium. W.F. gratefully acknowledges support by National Science Foundation under grant Nos. AST-2206494, AST-2308182, AST-2432037, and CAREER grant No. AST-2047919, the David and Lucile Packard Foundation and the Research Corporation for Science Advancement through Cottrell Scholar Award \#28284. V.K. is supported by the Gordon and Betty Moore Foundation (grant awards GBMF8477 and GBMF12341), through a Guggenheim Fellowship, and the D. I. Linzer Distinguished University Professorship fund. This research was supported in part through the computational resources and staff contributions provided for the Quest high performance computing facility at Northwestern University which is jointly supported by the Office of the Provost, the Office for Research, and Northwestern University Information Technology.

\textit{Software:} NumPy \citep{Harris2020}, SciPy \citep{Virtanen2020}, Astropy \citep{Astropy2013,Astropy2018,Astropy2022}, galpy \citep{Bovy:2014vfa}, pandas \citep{McKinney2010,pandas}, PyTables \citep{PyTables}, h5py \citep{2022zndo...6575970C}, and Matplotlib \citep{Hunter2007}. 

Claude Opus 5.5 (Anthropic) was used to assist with code verification and preparation of the public data release, while ChatGPT Sol 5.6 (OpenAI) was used to refine the language and readability of the manuscript. The authors reviewed and verified the resulting outputs and take responsibility for the scientific content of this work.


\section*{Data Availability}
The data supporting the findings of this work are publicly available at~\citet{gupta_2026_dns}.


\appendix

\section{Detailed modeling}
\label{appsec:detailed_modeling}

We provide here the numerical prescriptions used to construct the host
potentials, assign binary birth conditions, and follow the binaries to
merger. The orbit calculations use $R_0=8\,{\rm kpc}$ and $V_0=220\,{\rm km\,s^{-1}}$ as the internal length and velocity scales in \texttt{galpy}.

\subsection{Building the host-galaxy potential}
\label{appsubsec:host_potential}

\subsubsection{Stellar profiles}

The projected stellar light distribution is described by a S\'ersic profile,
\begin{equation}
\label{eq:sersic_profile}
    \Sigma(R)\propto
    \exp\left[-b_n\left(\frac{R}{R_{\rm half}}\right)^{1/n}\right],
\end{equation}
where $b_n$ is evaluated using the approximation of \citet{Ciotti:1999zs},
\begin{equation}
\label{eq:app_bn}
    b_n=2n-\frac{1}{3}+\frac{4}{405n}+\frac{46}{25515n^2}.
\end{equation}
For late-type hosts, the stellar disk has density
\begin{equation}
\label{eq:disk_density}
    \rho_\star(R,z)=\rho_{\star,0}
    \exp\left(-\frac{R}{h_R}-\frac{|z|}{h_z}\right).
\end{equation}
Its normalization, $\rho_{\star,0}=M_\star/(4\pi h_R^2h_z)$, is determined by the measured stellar mass. We construct the corresponding potential using \texttt{MN3ExponentialDiskPotential}, with an exponential vertical profile. The gravitational potential always follows the exponential stellar disk; a measured S\'ersic index different from 1 enters only the binary birth-radius distribution.

For early-type hosts, we use the Prugniel--Simien approximation to the
deprojected S\'ersic density \citep{1997A&A...321..111P},
\begin{equation}
\label{eq:app_ps_density}
    \rho_{\rm PS}(r)=\rho_0
    \left(\frac{r}{R_{\rm half}}\right)^{-p_n}
    \exp\left[-b_n\left(\frac{r}{R_{\rm half}}\right)^{1/n}\right],
\end{equation}
where
\begin{equation}
\label{eq:app_pn}
    p_n=1-\frac{0.6097}{n}+\frac{0.05463}{n^2}.
\end{equation}
The normalization is fixed by
\begin{equation}
\label{eq:app_ps_normalization}
    \rho_0=\frac{M_\star}{4\pi R_{\rm half}^3I_n},\qquad
    I_n=\frac{n\,\Gamma[n(3-p_n)]}{b_n^{\,n(3-p_n)}},
\end{equation}
so that the Prugniel--Simien profile integrates to $M_\star$. We then apply the deprojection correction of
\citet{2020A&A...635A..20V},
\begin{equation}
\label{eq:app_vm_density}
    \rho_\star(r)=\rho_{\rm PS}(r)\,
    10^{P[\log_{10}(r/R_{\rm half}),\log_{10}n]},
\end{equation}
where the polynomial $P$ is specified in their Table~B.1. The corrected profile is supplied directly to \texttt{SCFPotential.from\_density}, without an additional mass renormalization. We retain only the spherical monopole ($L=0$), with radial expansion order $N=24$ and scale length $R_{\rm half}$.


\subsubsection{Morphology-dependent halo scalings}
\label{appsubsubsec:halo_scalings}

For the $M_B$-anchored prescription, the rest-frame absolute $B$-band magnitude is converted to luminosity using
\begin{equation}
\label{eq:app_bband_luminosity}
    \frac{L_B}{L_{B,\odot}}
    =10^{(M_{B,\odot}-M_B)/2.5},\qquad M_{B,\odot}=5.48.
\end{equation}
For early-type hosts, with
$\ell_B=\log_{10}(L_B/L_{B,\odot})-11$, we adopt the luminosity
scalings of \citet{Thomas:2008ds},
\begin{align}
    \log_{10}\left(\frac{r_h}{\rm kpc}\right)
    &=1.54+0.63\ell_B,
    \label{eq:app_early_rh}\\
    \log_{10}\left(\frac{v_h}{\rm km\,s^{-1}}\right)
    &=2.78+0.21\ell_B.
    \label{eq:app_early_vh}
\end{align}
We use the circular velocity intercept $2.78$, consistent with the halo velocity scale in \citet{Schulze_2011}, rather than the value $0.78$ printed in \citet{Thomas:2008ds}. For late-type hosts, the relations of \citet{Kormendy:2014rfa} give
\begin{align}
    r_h&=4.80\,{\rm kpc}
    \left(\frac{L_B}{10^9L_{B,\odot}}\right)^{0.446},
    \label{eq:app_late_rh}\\
    \sigma_h&=44.8\,{\rm km\,s^{-1}}
    \left(\frac{L_B}{10^9L_{B,\odot}}\right)^{0.229},
    \label{eq:app_late_vh}
\end{align}
with $v_h=\sqrt{2}\,\sigma_h$. The resulting $(r_h,v_h)$ pairs determine the cored-logarithmic halos used in the luminosity-anchored variations.


\subsubsection{Halo mass normalization and truncation}
\label{appsubsubsec:halo_truncation}

For the circular-speed curve in Equation~\ref{eq:log_reference_vcirc}, the enclosed halo mass is
\begin{equation}
\label{eq:app_log_mass}
    M_h(<r)=\frac{v_h^2r^3}{G(r^2+r_h^2)}.
\end{equation}
In the $M_{\star}$-anchored prescription, we infer $M_{200}$ by inverting the redshift-dependent stellar-to-halo mass relation of \citet{2013MNRAS.428.3121M}. We obtain the concentration $c_{200}$ from \citet{Dutton:2014xda} and set
\begin{equation}
\label{eq:halo_radius}
    r_{200}=\left[\frac{GM_{200}}{100H^2(z)}\right]^{1/3},
    \qquad r_h=\frac{r_{200}}{c_{200}}.
\end{equation}
The concentration relation was calibrated for NFW halos; here it provides a characteristic radius for the adopted cored-logarithmic profile, rather than defining an NFW potential. The velocity normalization is
\begin{equation}
\label{eq:halo_velocity_norm}
    v_h^2=\frac{GM_{200}}{r_{200}}\left(1+c_{200}^{-2}\right),
\end{equation}
which ensures that $M_h(<r_{200})=M_{200}$ exactly.

In the $M_B$-anchored prescription, $r_h$ and $v_h$ instead follow the relations above. The radius satisfying a mean enclosed density of $200\rho_{\rm crit}(z)$ is
\begin{equation}
\label{eq:app_mb_r200}
    r_{200}=\left[\left(\frac{v_h}{10H(z)}\right)^2-r_h^2\right]^{1/2},
\end{equation}
and $M_{200}$ is evaluated from Equation~\ref{eq:app_log_mass}.

For either normalization, the halo is truncated at $r_{200}$. Taking the potential to vanish at infinity, the corresponding continuous potential is
\begin{equation}
\label{eq:app_truncated_potential}
    \Phi_h(r)=
    \begin{cases}
    \displaystyle \Phi_{200}+\frac{v_h^2}{2}
      \ln\left(\frac{r^2+r_h^2}{r_{200}^2+r_h^2}\right),
      &r\leq r_{200},\\[7pt]
    \displaystyle -\frac{GM_{200}}{r},&r>r_{200},
    \end{cases}
\end{equation}
where $\Phi_{200}=-GM_{200}/r_{200}$. The potential and radial force are continuous at the boundary. We implement this profile using \texttt{interpSphericalPotential} in \texttt{galpy}. The stellar potential is added without modification.


\subsubsection{Redshift-dependent host potentials}
\label{appsubsubsec:evolving_potential}

In the evolving models, the halo mass at $z_{\rm obs}$ is determined from the selected normalization prescription and evolved backward using the mean accretion rate of \citet{Fakhouri_2010}. At earlier epochs, the stellar mass is adjusted by the relative change predicted by the stellar-to-halo mass relation of \citet{2013MNRAS.428.3121M}, with the measured stellar mass at $z_{\rm obs}$ retained as the normalization. The half-light radius follows
\begin{equation}
\label{eq:host_size_evolution}
    R_{\rm half}(z)=R_{\rm half}(z_{\rm obs})
    \left[\frac{M_\star(z_{\rm str})}{M_\star(z_{\rm obs})}\right]^\alpha
    \left[\frac{1+z_{\rm str}}{1+z_{\rm obs}}\right]^\beta,
\end{equation}
where $z_{\rm str}=\min(z,2.5)$ and $(\alpha,\beta)=(0.20,-0.75)$ for late-type hosts and $(0.70,-1.48)$ for early-type hosts \citep{vanderWel:2014wba}. The stellar mass and half-light radius remain fixed above $z=2.5$, while the halo mass continues to evolve.

We approximate the evolution of each host's gravitational potential using snapshots at uniformly spaced cosmic ages, extending backward from $z_{\rm obs}$ to the earliest relevant binary formation epoch, but no earlier than $z=6$. The number of snapshots is chosen so that their spacing does not exceed $0.4\,{\rm Gyr}$. For each binary, we draw its initial position and velocity using the snapshot closest to its formation time. We then follow its motion through three successive phases: birth to SN1, SN1 to SN2, and SN2 to merger. Each phase is divided into equal time intervals of no more than $0.4\,{\rm Gyr}$, with the potential held fixed within each interval at the snapshot closest to its midpoint in cosmic time.


\subsection{Numerical sampling of the birth phase space}
\label{app:birth_sampling}

Birth radii are generated by numerically integrating their radial probability densities and applying inverse-transform sampling. For late-type hosts, the cylindrical radius is drawn from Equation~\ref{eq:disk_birth_radius} on a linear grid of 5000 points extending from $0$ to $15f_{\rm young}R_{\rm half}$. The azimuth $\phi$ is uniform over $[0,2\pi)$, while the vertical position is drawn from a symmetric exponential (Laplace) distribution of scale $h_z$. Thus,
\begin{equation}
\label{eq:app_disk_position}
    (x,y,z)=(R\cos\phi,R\sin\phi,z),
\end{equation}
with initial velocity
\begin{equation}
\label{eq:app_disk_velocity}
    (v_x,v_y,v_z)=
    \left(-v_c(R)\sin\phi,\,v_c(R)\cos\phi,\,0\right).
\end{equation}
The circular speed is evaluated in the midplane of the total
potential. The vertical scale height is always defined by the
stellar disk and is not changed by $f_{\rm young}$.

For early-type hosts, we sample the three-dimensional radius from
\begin{equation}
\label{eq:spheroid_birth_radius}
    p(r)\,dr\propto 4\pi r^2\rho_\star(r)\,dr,
\end{equation}
using a logarithmic grid of 5000 points between $10^{-4}\,{\rm kpc}$
and $15\,R_{\rm half}$. The angular coordinates are isotropic. We compute the radial velocity dispersion from the spherical Jeans equation,
\begin{equation}
\label{eq:isotropic_jeans}
    \sigma_r^2(r)=\frac{1}{\rho_\star(r)}
    \int_r^{r_{\rm out}}\rho_\star(s)\frac{v_c^2(s)}{s}\,ds,
\end{equation}
with $r_{\rm out}=200\,R_{\rm half}$. The integral is evaluated on a logarithmic grid of 4000 points and the dispersion interpolated to each sampled radius. Each Cartesian velocity component is then drawn independently from $\mathcal{N}[0,\sigma_r^2(r)]$. For evolving hosts, both the sampled stellar distribution and the velocity field correspond to the assigned formation-epoch snapshot.


\subsection{SN transformations and trajectory integration}
\label{appsubsec:kick_geometry}

\subsubsection{Orbital-frame construction}

The natal kick at each SN is specified by the \texttt{POSYDON} array $(w,\phi_k,\theta_k,\mathcal{M})$, containing its magnitude, two directional angles, and the mean anomaly at the explosion. We initially align its angular momentum with that of the galactocentric motion,
\begin{equation}
\label{eq:app_initial_lhat}
    \widehat{\boldsymbol{L}}_0=
    \frac{\boldsymbol{r}_0\times\boldsymbol{V}_0}
    {|\boldsymbol{r}_0\times\boldsymbol{V}_0|}.
\end{equation}
For nearly radial galactocentric motion, where the cross product becomes numerically negligible, we instead adopt $\widehat{\boldsymbol{L}}_0=(0,0,1)$.

Given the orbital angular momentum direction $\widehat{\boldsymbol{L}}_{\rm pre}$ before an explosion, we choose a reference vector $\boldsymbol{q}$ that is not parallel to it and set
\begin{align}
\label{eq:app_plane_basis}
    \widehat{\boldsymbol{e}}_1
    &=\frac{\boldsymbol{q}-(\boldsymbol{q}\cdot
       \widehat{\boldsymbol{L}}_{\rm pre})
       \widehat{\boldsymbol{L}}_{\rm pre}}
      {|\boldsymbol{q}-(\boldsymbol{q}\cdot
       \widehat{\boldsymbol{L}}_{\rm pre})
       \widehat{\boldsymbol{L}}_{\rm pre}|},
    \nonumber\\
    \widehat{\boldsymbol{e}}_2
    &=\widehat{\boldsymbol{L}}_{\rm pre}
       \times\widehat{\boldsymbol{e}}_1.
\end{align}
This fixes an otherwise arbitrary in-plane reference direction.


\subsubsection{Eccentric pre-SN orbit and natal kick}

At each explosion, the pre-SN semi-major axis $a$, eccentricity $e$,
and mean anomaly $\mathcal{M}$ determine the instantaneous orbital
configuration. We solve Kepler's equation
\begin{equation}
\label{eq:app_kepler}
    \mathcal{M}=\mathcal{E}-e\sin\mathcal{E}
\end{equation}
for the eccentric anomaly $\mathcal{E}$. The relative separation
and radial and tangential velocities are then
\begin{align}
\label{eq:app_eccentric_orbit}
    r_{\rm rel}&=a(1-e\cos\mathcal{E}),
    \nonumber\\
    v_r&=\sqrt{\frac{GM_{\rm pre}}{a}}
         \frac{e\sin\mathcal{E}}{1-e\cos\mathcal{E}},
    \nonumber\\
    v_t&=\sqrt{\frac{GM_{\rm pre}}{a}}
         \frac{\sqrt{1-e^2}}{1-e\cos\mathcal{E}},
\end{align}
where $M_{\rm pre}$ is the total pre-SN mass. The sign of $v_r$
distinguishes the inward and outward portions of the orbit. We
obtain the true anomaly $\nu$ from
\begin{equation}
\label{eq:app_true_anomaly}
    \cos\nu=\frac{\cos\mathcal{E}-e}
                 {1-e\cos\mathcal{E}},
    \qquad
    \sin\nu=\frac{\sqrt{1-e^2}\sin\mathcal{E}}
                 {1-e\cos\mathcal{E}}.
\end{equation}
and construct the instantaneous separation and tangential directions,
\begin{equation}
\label{eq:app_sn_basis}
    \widehat{\boldsymbol{x}}
    =\cos\nu\,\widehat{\boldsymbol{e}}_1
      +\sin\nu\,\widehat{\boldsymbol{e}}_2,
    \qquad
    \widehat{\boldsymbol{y}}=
      \widehat{\boldsymbol{L}}_{\rm pre}
      \times\widehat{\boldsymbol{x}}.
\end{equation}
The corresponding relative position and velocity are
\begin{equation}
\label{eq:app_pre_sn_orbit}
    \boldsymbol{r}_{\rm rel,pre}
      =r_{\rm rel}\widehat{\boldsymbol{x}},\qquad
    \boldsymbol{v}_{\rm rel,pre}
      =v_r\widehat{\boldsymbol{x}}+v_t\widehat{\boldsymbol{y}}.
\end{equation}

The \texttt{POSYDON} polar angle $\theta_k$ is measured from the instantaneous relative velocity direction, while $\phi_k=0$ points along the orbital angular momentum. Expressing the kick in the $(\widehat{\boldsymbol{x}},\widehat{\boldsymbol{y}}, \widehat{\boldsymbol{L}}_{\rm pre})$ basis gives
\begin{align}
\label{eq:app_local_kick}
    w_x&=w\left(
      \sin\theta_k\sin\phi_k\frac{v_t}{v_{\rm rel}}
      +\cos\theta_k\frac{v_r}{v_{\rm rel}}\right),
    \nonumber\\
    w_y&=w\left(
      -\sin\theta_k\sin\phi_k\frac{v_r}{v_{\rm rel}}
      +\cos\theta_k\frac{v_t}{v_{\rm rel}}\right),
    \nonumber\\
    w_z&=w\sin\theta_k\cos\phi_k,
\end{align}
where $v_{\rm rel}=(v_r^2+v_t^2)^{1/2}$. The kick vector in the
galactocentric frame is given by
\begin{equation}
\label{eq:app_galactic_kick}
    \boldsymbol{w}_{\rm gal}=
    w_x\widehat{\boldsymbol{x}}+
    w_y\widehat{\boldsymbol{y}}+
    w_z\widehat{\boldsymbol{L}}_{\rm pre}.
\end{equation}
When the SN1 mean anomaly is absent from the \texttt{POSYDON}
output, it is drawn uniformly from $[0,2\pi)$.


\subsubsection{Systemic recoil and orbital-plane evolution}

We label the exploding star $A$ and its companion $B$. From the
pre-SN systemic velocity $\boldsymbol{V}_{\rm pre}$, the individual
stellar velocities are reconstructed as
\begin{align}
\label{eq:app_pre_sn_velocities}
    \boldsymbol{v}_{A,\rm pre}
      &=\boldsymbol{V}_{\rm pre}
        +\frac{m_{B,\rm pre}}{M_{\rm pre}}
         \boldsymbol{v}_{\rm rel,pre},
    \nonumber\\
    \boldsymbol{v}_{B,\rm pre}
      &=\boldsymbol{V}_{\rm pre}
        -\frac{m_{A,\rm pre}}{M_{\rm pre}}
         \boldsymbol{v}_{\rm rel,pre}.
\end{align}
The natal kick is applied to the exploding star,
\begin{equation}
\label{eq:app_post_sn_stellar_velocities}
    \boldsymbol{v}_{A,\rm post}
      =\boldsymbol{v}_{A,\rm pre}+\boldsymbol{w}_{\rm gal},
    \qquad
    \boldsymbol{v}_{B,\rm post}=\boldsymbol{v}_{B,\rm pre}.
\end{equation}
The systemic velocity after the explosion is
\begin{equation}
\label{eq:app_post_sn_com}
    \boldsymbol{V}_{\rm post}=
    \frac{m_{A,\rm post}\boldsymbol{v}_{A,\rm post}
      +m_{B,\rm post}\boldsymbol{v}_{B,\rm post}}
     {m_{A,\rm post}+m_{B,\rm post}}.
\end{equation}
This accounts for both the natal kick and the recoil from
instantaneous mass loss \citep{1961BAN....15..265B}. The internal angular-momentum direction after the explosion follows from
\begin{equation}
\label{eq:app_post_sn_lhat}
    \widehat{\boldsymbol{L}}_{\rm post}=
    \frac{\boldsymbol{r}_{\rm rel,pre}
      \times\boldsymbol{v}_{\rm rel,post}}
     {|\boldsymbol{r}_{\rm rel,pre}
      \times\boldsymbol{v}_{\rm rel,post}|},
\end{equation}
where $\boldsymbol{v}_{\rm rel,post} =\boldsymbol{v}_{A,\rm post}-\boldsymbol{v}_{B,\rm post}$. The post-SN1 angular momentum defines the orbital plane used to reconstruct SN2.


\subsubsection{Galactic integration and inspiral time}

We integrate the center-of-mass trajectory in three intervals: formation to the first SN, between the two SNe, and from the second SN to merger. The first two durations follow from the recorded \texttt{POSYDON} evolutionary times, measured relative to the binary's initial time $t_{\rm ini}$. The trajectory is integrated with the adaptive eighth-order Dormand--Prince integrator \texttt{dop853\_c} in \texttt{galpy} \citep{DORMAND198019}. Positions are continuous at each explosion, while the systemic velocity changes according to Equation~\ref{eq:app_post_sn_com}. The galactic potential is treated according to the static or evolving prescription described in Section~\ref{subsubsec:host_evolution}.

After the second SN, we calculate the GW inspiral time from the surviving DNS parameters using the fitting formula \citep{Mandel:2021fra},
\begin{align}
\label{eq:app_peters_time}
    t_{\rm GW}&=
    \frac{5c^5a^4}{256G^3m_1m_2(m_1+m_2)}
    (1-e^2)^{7/2} \times\left(
      1+0.27e^{10}+0.33e^{20}+0.2e^{1000}\right),
\end{align}
where $m_1$, $m_2$, $a$, and $e$ are the component masses, semi-major axis, and eccentricity following the second SN. We retain binaries with $t_{\rm GW}\leq13.8\,{\rm Gyr}$. Evolving trajectories are additionally required to satisfy
\begin{equation}
\label{eq:app_cosmic_age_condition}
    t_{\rm d}<t_{\rm U}(z_{\rm obs})-0.25\,{\rm Gyr},
\end{equation}
where $t_{\rm d}$ is the time from stellar binary formation to merger of the DNS. This imposes a minimum cosmic age of $250\,{\rm Myr}$ for binary formation. Binaries failing these conditions do not contribute a valid merger position to the corresponding model distributions.


\subsection{Star-formation history weighting and projection along line of sight}
\label{app:sfr_conditioning}

\subsubsection{Conversion from mass-weighted stellar age}

The host catalog provides a mass-weighted stellar age $t_m$ and star-formation timescale $\tau$, whereas the delayed-$\tau$ model is expressed in terms of the elapsed time since the onset of star formation. We obtain this age, $t_{\rm age}$, by solving
\begin{equation}
\label{eq:app_mass_weighted_age}
    t_m=t_{\rm age}-
    \frac{\displaystyle\int_0^{t_{\rm age}}
      t^2e^{-t/\tau}\,dt}
    {\displaystyle\int_0^{t_{\rm age}}
      te^{-t/\tau}\,dt}.
\end{equation}
Writing $x=t_{\rm age}/\tau$ and denoting the regularized lower incomplete gamma function by $P(s,x)$, this becomes
\begin{equation}
\label{eq:app_mass_weighted_age_gamma}
    t_m=t_{\rm age}-2\tau\frac{P(3,x)}{P(2,x)}.
\end{equation}
We solve this expression numerically for each host and require $t_{\rm age}\leq13.8\,{\rm Gyr}$.


\subsubsection{Delay-time weights and resampling}

For each DNS, the required formation time within the host's star-formation history is $t_{{\rm form},i}=t_{\rm age}-t_{{\rm delay},i}$.
Systems with nonfinite or negative delays, or formation times outside $[0,t_{\rm age}]$, receive zero weight. For the remaining systems,
\begin{equation}
\label{eq:app_sfr_weight}
    w_i=t_{{\rm form},i}
    \exp\left(-\frac{t_{{\rm form},i}}{\tau}\right),
    \qquad p_i=\frac{w_i}{\sum_jw_j}.
\end{equation}
The formation time appearing here is measured from the onset of star formation in the host, not from the beginning of cosmic time. The cosmological formation epoch of an evolving trajectory is instead determined from its delay time and the observed merger redshift.


\subsubsection{Line-of-sight projection}

Before applying the star-formation weights, each three-dimensional trajectory is projected along five independently drawn isotropic lines of sight. We sample $\mu$ uniformly from $[-1,1]$ and
$\varphi$ uniformly from $[0,2\pi)$, giving
\begin{equation}
\label{eq:app_los}
    \widehat{\boldsymbol{n}}=
    \left(\sqrt{1-\mu^2}\cos\varphi,
    \sqrt{1-\mu^2}\sin\varphi,\mu\right).
\end{equation}
For a merger at $\boldsymbol{r}_{\rm m}$, the projected offset is
\begin{equation}
\label{eq:app_projected_offset}
    R_{\rm proj}=
    \left[|\boldsymbol{r}_{\rm m}|^2
    -(\boldsymbol{r}_{\rm m}\cdot\widehat{\boldsymbol{n}})^2
    \right]^{1/2}.
\end{equation}
The birth and merger positions are projected along the same viewing direction. The resulting realizations are subsequently resampled according to the star-formation weights, preserving their paired offsets and corresponding $P_{\rm cc}$ values.


\subsection{Convolution with host-specific positional uncertainties}
\label{appsubsec:positional_uncertainties}

For comparisons with the observed SGRB offsets, we account for the reported positional uncertainties of individual bursts by convolving the simulated offsets with a Rician distribution~\citep{Bloom:2000pq}. For each host, let $R$ denote the intrinsic projected merger offset and $\sigma_R$ its reported $1\sigma$ positional uncertainty. We implement this convolution by drawing two independent standard normal variates, $X,Y\sim\mathcal{N}(0,1)$, and assigning each simulated merger a perturbed offset
\begin{equation}
\label{eq:app_rician_sampling}
R_{\rm meas}=
\sqrt{(R+\sigma_R X)^2+(\sigma_R Y)^2}.
\end{equation}
The uncertainty $\sigma_R$ is taken from the observed burst associated with the host in which the merger is simulated. The resulting offset is then normalized by that host's $R_{\rm half}$.


\section{Intrinsic offset distributions by host morphology}
\label{appsec:intrinsic_morphology}

\begin{figure*}
    \centering
    \includegraphics[width=0.85\linewidth, trim={0.4cm 0.4cm 0.4cm 0.4cm}, clip]{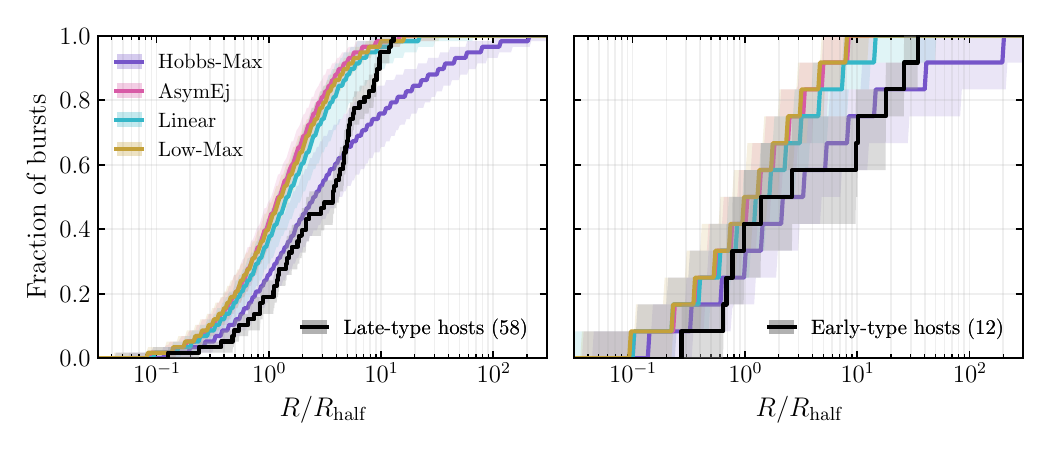}
    \caption{
    Intrinsic projected offset distributions for late-type
    (left; 58 hosts) and early-type (right; 12 hosts)
    galaxies, compared with the observed offsets (black).
    The simulated offsets are shown without positional-error
    convolution or $P_{\rm cc}$ selection. Colored curves
    indicate the median predictions for the four natal-kick
    prescriptions, with shaded regions showing their
    $1\sigma$-equivalent intervals across mock realizations.
    Gray regions show the observational bootstrap intervals.}
    \label{fig:offset_morphology_intrinsic}
\end{figure*}

\begin{figure*}
    \centering
    \includegraphics[width=0.85\linewidth, trim={0.4cm 0.4cm 0.4cm 0.4cm}, clip]{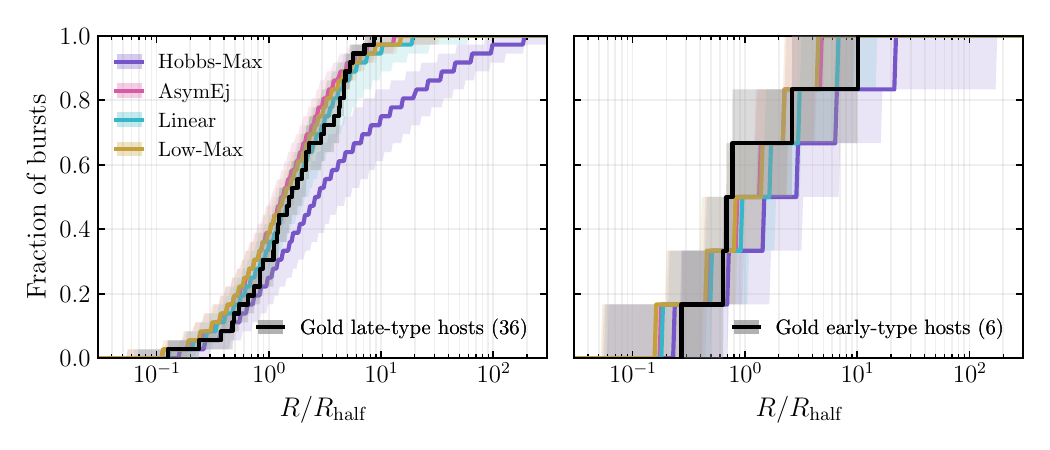}
    \caption{
    Same as Figure~\ref{fig:offset_morphology_intrinsic}, but restricted to the 42 Gold hosts: 36 late-type (left) and 6 early-type (right).}
    \label{fig:offset_morphology_intrinsic_gold}
    
\end{figure*}

Figures~\ref{fig:offset_morphology_intrinsic} and~\ref{fig:offset_morphology_intrinsic_gold} show the predicted offset distributions without convolution with host-specific error or host-association selection, for the full host sample and the Gold subsample, respectively. For the full sample (Figure~\ref{fig:offset_morphology_intrinsic}), the differences between the natal-kick prescriptions are considerably more pronounced than in the observational comparison of Figure~\ref{fig:offset_morphology}. In late-type hosts, the AsymEj, Linear, and Low-Max populations produce substantially smaller offsets, with only $\simeq19$--$26\%$ of mergers beyond $3\,R_{\rm half}$, compared with $\simeq45\%$ for Hobbs-Max and $53\%$ of the observed SGRBs. A similar difference is seen among early-type hosts, although the small sample and the broad observed distribution limit the comparison.

Restricting the sample to Gold hosts (Figure~\ref{fig:offset_morphology_intrinsic_gold}) substantially reduces the discrepancy for the moderate-kick populations. Their predicted offsets are broadly comparable to those observed among confidently associated bursts, whereas the Hobbs-Max distributions remain more extended. However, the Gold sample is itself selected through a stringent chance-coincidence criterion, which favors smaller offsets. Applying the corresponding association selection to the simulated populations also suppresses their differences, as seen in Figure~\ref{fig:offset_ecdf_data_comp}.

The differences between the full and Gold samples are particularly informative. Among all late-type hosts, $53\%$ of the observed bursts lie beyond $3\,R_{\rm half}$, compared with only $\simeq19$--$26\%$ of mergers predicted by the moderate-kick populations and $\simeq45\%$ by Hobbs-Max. Restricting the comparison to Gold hosts reduces the observed fraction to $31\%$, much closer to the $\simeq22$--$28\%$ predicted by the moderate-kick models. The contrast is even more striking for early-type galaxies, where four of the 12 observed bursts lie at $\simeq10$--$35\,R_{\rm half}$, all belonging to the Silver or Bronze samples. Among the six Gold early-type hosts, only one burst lies beyond $3\,R_{\rm half}$, consistent with the $\simeq17\%$ predicted by the moderate-kick populations. Hence, much of the disagreement between these populations and the full observed sample is associated with the relatively large offsets of the less confidently identified hosts. This raises the possibility that some of these bursts have been associated with luminous galaxies at larger separations rather than their fainter, closer true hosts.

However, the comparison also demonstrates the importance of accounting for host-specific positional uncertainties. The intrinsic distributions in Figure~\ref{fig:offset_morphology_intrinsic} show a substantially larger discrepancy between the moderate-kick populations and the observations than the corresponding distributions in Figure~\ref{fig:offset_morphology}, where these uncertainties and host-association selection are included. In particular, convolving the predicted offsets with the reported positional uncertainties broadens the distributions, allowing binaries with relatively small intrinsic offsets to appear at larger separations. This effect is appreciable because, for 15 of the 69 hosts with reported uncertainties, the positional uncertainty exceeds the measured offset itself. Host-association selection further modifies the comparison by preferentially suppressing the extended tail of the strong-kick populations. These effects are important when interpreting the apparent preference for strong kicks, particularly at intermediate offsets where the moderate-kick populations otherwise predict too few mergers.


\section{Evolutionary channels and systemic recoils in the Hobbs-Max populations}
\label{app:channel_census}

The analyses in Sections~\ref{subsubsec:escape_assoc} and~\ref{subsubsec:binary_recoil} identify substantial differences in unbound fraction and merger offsets among the Hobbs-Max models, associated in part with the mass lost during the second SN. Here, we connect these differences to the evolutionary histories of the binaries that survive both explosions, and examine how the resulting SN2 progenitors acquire their systemic recoils.

\subsection{Selection of evolutionary channels by natal kicks}

The survival of strong natal kicks depends on when the binary undergoes orbital tightening. In the standard DNS channel, the secondary remains hydrogen-rich at SN1 and subsequently enters a CE with the first-born NS \citep{Chattaraj:2025rig}. SN1 typically occurs at separations of $\simeq500$--$1300\,R_\odot$, where the orbital velocities are only tens of $\mathrm{km\,s^{-1}}$. An alternative pathway undergoes CE evolution before SN1, often involving both stellar cores, and reaches the first SN at separations of only $\simeq6$--$12\,R_\odot$. The much larger orbital velocities of these compact progenitors make them more likely to survive kicks drawn from the same Hobbs-Max distribution.

To quantify the relative importance of these pathways, we examined the full \texttt{POSYDON} evolutionary histories of the DNSs in all 25 model populations. Among the 84,113 DNSs in the combined, unweighted sample, only $2.6\%$ experienced CE evolution before SN1. Of these, $1.9\%$ of the full population underwent a double-core CE, consistent with the $\lesssim2\%$ contribution reported by \citet{Chattaraj:2025rig}. The small overall contribution of this channel conceals its importance under strong natal kicks. Of the 646 DNSs surviving both SNe across the nine Hobbs-Max models, 206 ($32\%$) experienced CE evolution before SN1, and the corresponding fraction among systems that merge within $13.8\,{\rm Gyr}$ is $29\%$. By comparison, pre-SN1 CE systems account for only $0.2\%$, $0.8\%$, and $0.1\%$ of merging DNSs in the AsymEj, Linear, and Low-Max populations, respectively. 

The difference arises from the relative survival of the two pathways. For example, with otherwise matched S16 and 2PMT prescriptions, the Hobbs-Max model (MODEL01) produces only 28 standard-channel DNSs, compared with 2826 under AsymEj (MODEL02). For the pre-SN1 CE channel, the corresponding numbers are 12 and 104. Thus, strong kicks suppress the standard pathway by approximately two orders of magnitude in this comparison, but the already compact pre-SN1 CE pathway by less than one order of magnitude. The latter consequently makes a much larger relative contribution to the surviving Hobbs-Max population.

\begin{figure}
    \centering
    \includegraphics[width=0.50\columnwidth, trim={0.4cm 0.4cm 0.4cm 0.4cm}, clip]
    {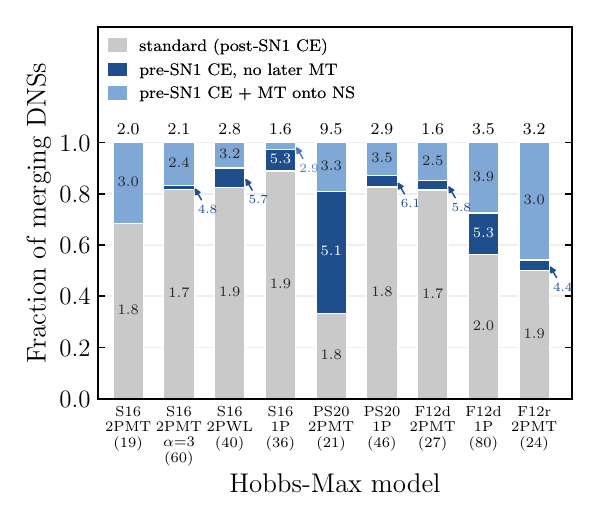}
    \caption{
    Formation channel composition of the merging DNSs in the nine Hobbs-Max models. Gray denotes the standard channel with CE evolution after SN1; dark and light blue denote pre-SN1 CE systems without and with subsequent mass transfer (MT) onto the first-born NS, respectively. Values inside the bars give the median pre-SN2 progenitor mass in $M_\odot$. Parentheses below each model give the number of distinct merging DNSs, while values above the bars give the median host-weighted projected merger offset in units of $R_{\rm half}$. The CE treatment sets only how the residual hydrogen-rich layer is removed after a successful envelope ejection: 1P strips to the core boundary in a single step, while 2PMT and 2PWL remove the leftover layer in a second phase of stable mass transfer or wind loss, respectively.
    }
    \label{fig:app_hobbs_channels}
\end{figure}


\subsection{Formation channels and the mass lost at SN2}

The two evolutionary pathways differ in the masses of the helium stars approaching SN2. In the standard channel, CE evolution after SN1 typically leaves a helium star of $\simeq3\,M_\odot$, with subsequent stable Case BB mass transfer reducing its mass to $\simeq1.7$--$2.0\,M_\odot$ before collapse. Systems that undergo CE evolution before SN1 avoid the subsequent CE with the first-born NS and can reach SN2 with considerably larger masses. Figure~\ref{fig:app_hobbs_channels} shows that, among pre-SN1 CE systems, those without subsequent mass transfer onto the NS have median pre-SN2 masses of $\simeq4.4$--$6.1\,M_\odot$, compared with $\simeq2.4$--$3.9\,M_\odot$ for systems that undergo later mass transfer. These differences may reflect both the initial masses of the progenitors and their subsequent stripping histories, whose relative contributions we do not isolate here.

The two Hobbs-Max models with the largest median SN2 mass losses, MODEL03 (PS20 with 2PMT) and MODEL19 (F12d with 1P), both contain substantial contributions from pre-SN1 CE systems with relatively massive helium stars at collapse. However, a large contribution from this pathway does not necessarily imply substantial SN2 mass loss. For example, although $50\%$ of the merging DNSs in MODEL07 (F12r with 2PMT) experienced CE evolution before SN1, most of these systems subsequently undergo mass transfer onto the NS and reach SN2 with helium star masses of $\simeq3.0\,M_\odot$. Its median SN2 mass loss remains below $1\,M_\odot$. The masses lost at SN2 thus depend on the properties and evolutionary histories of the surviving progenitors, as well as on the adopted SN prescription, which determines whether a given stellar core forms a NS or BH and the mass of the resulting remnant.

\begin{figure}
    \centering
    \includegraphics[width=0.45\columnwidth, trim={0.4cm 0.4cm 0.4cm 0.4cm}, clip]
    {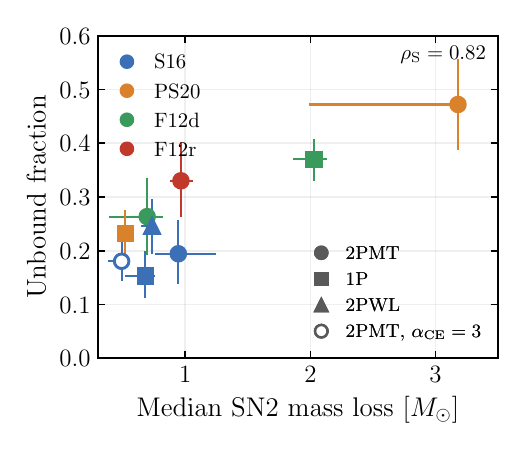}
    \caption{
    Fraction of mergers that are gravitationally unbound from their hosts against the median mass lost during the second SN for the nine Hobbs-Max models. Colors distinguish the SN prescriptions, while marker shapes denote the CE treatment. The open circle identifies the 2PMT model with $\alpha_{\rm CE}=3$; all other models adopt $\alpha_{\rm CE}=1$. Unbound fractions are calculated over all 70 hosts with star-formation history weighting, without $P_{\rm cc}$ selection. Error bars show the $1\sigma$-equivalent intervals obtained by resampling the distinct DNSs in each model.
    }
    \label{fig:app_hobbs_massloss}
\end{figure}

Figure~\ref{fig:app_hobbs_massloss} shows the relationship between SN2 mass loss and the host escape fractions discussed in Section~\ref{subsubsec:escape_assoc}. Across the nine Hobbs-Max models, the median SN2 mass loss, $\Delta M_{\rm SN2}=m_{2,\rm pre}-m_{2,\rm NS}$, correlates with the unbound fraction (Spearman $\rho_{\rm S}=0.82$, $p=0.007$). MODEL03 and MODEL19 have median mass losses of $3.18\,M_\odot$ and $2.03\,M_\odot$, respectively, with corresponding unbound fractions of $0.47$ and $0.37$. The remaining models typically lose $\simeq0.5$--$1.0\,M_\odot$ and have unbound fractions of $\simeq0.15$--$0.33$. Since both mass loss and natal kicks influence which binaries survive SN2 and the systemic velocities they acquire, this correlation cannot be attributed to mass loss alone. We examine these contributions separately in the following subsection.


\subsection{Systemic recoil and survival through SN2}
\label{appsubsec:kick_angle}

To understand the correlation between SN2 mass loss and the host escape fraction, we separate the contributions of mass loss and the natal kick to the systemic recoil. In the pre-SN binary center-of-mass frame, the velocity change is
\begin{equation}
    \Delta\boldsymbol{V}_{\rm sys}
    =
    -\frac{\Delta M_{\rm SN2}}
    {m_1+m_{2,\rm NS}}\,
    \boldsymbol{v}_{2,\rm pre}
    +
    \frac{m_{2,\rm NS}}
    {m_1+m_{2,\rm NS}}\,
    \boldsymbol{w}_2,
    \label{eq:app_sn2_recoil}
\end{equation}
where $m_1$ is the mass of the first-born NS, $\boldsymbol{v}_{2,\rm pre}$ is the instantaneous orbital velocity of the exploding star relative to the pre-SN center of mass, and $\boldsymbol{w}_2$ is the natal kick imparted to the second-born NS. The first term is the Blaauw recoil, and the second is the natal kick contribution.

Among the 353 distinct merging Hobbs-Max DNSs, the median systemic recoil increases from $43\,{\rm km\,s^{-1}}$ for systems losing less than $0.5\,M_\odot$ at SN2 to $193$, $288$, and $314\,{\rm km\,s^{-1}}$ for mass loss intervals of $0.5$--$1.5$, $1.5$--$3$, and $>3\,M_\odot$, respectively. The corresponding median magnitudes of the Blaauw recoil are $30$, $63$, $159$, and
$136\,{\rm km\,s^{-1}}$. The differences in systemic recoil are not accounted for by mass loss alone. Among these surviving systems, the median SN2 natal kick increases from $48\,{\rm km\,s^{-1}}$ in the lowest mass loss interval to $303$--$364\,{\rm km\,s^{-1}}$ in the higher mass loss intervals. Although SN2 mass loss and systemic recoil are correlated across the merging DNSs (Spearman $\rho_{\rm S}=0.69$), this correlation is also shaped by which binaries survive the explosion.

For an initially circular orbit without a natal kick, instantaneous loss of more than half the total binary mass would unbind the system. A natal kick with a component opposing the exploding star's orbital motion can instead reduce the relative velocity of the two remnants, allowing the binary to remain bound. Importantly, the Blaauw recoil is also directed opposite to the exploding star's orbital motion. Kicks that help the binary survive substantial mass loss can therefore reinforce the Blaauw recoil, imparting a large systemic velocity to the surviving DNS. For eccentric pre-SN orbits, survival additionally depends on the orbital phase at which the explosion occurs.

\begin{figure}
    \centering
    \includegraphics[width=0.45\columnwidth, trim={0.4cm 0.4cm 0.4cm 0.4cm}, clip]
    {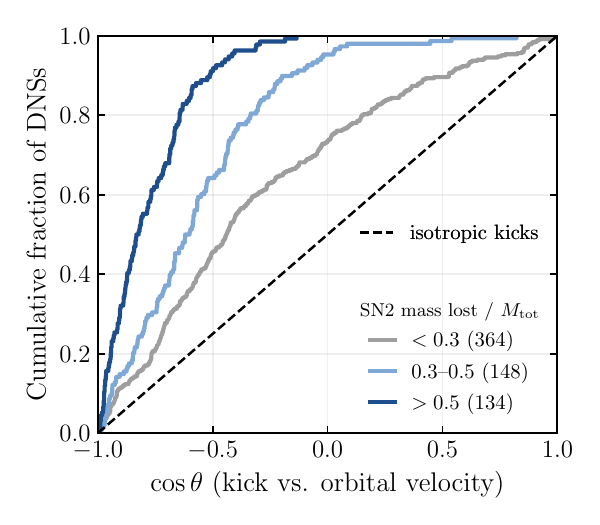}
    \caption{
    Cumulative distribution of $\cos\theta$, where $\theta$ is the angle between the SN2 natal kick and the exploding star's instantaneous orbital velocity before collapse. All 646 surviving Hobbs-Max DNSs are included, grouped by the fraction of their total pre-SN2 binary mass lost during the explosion. Numbers in parentheses give the number of distinct DNSs in each interval. The dashed line represents an isotropic distribution of kick directions, for which $\cos\theta$ is uniformly distributed. Negative values correspond to kicks with a component opposing the orbital motion.
    }
    \label{fig:app_hobbs_kick_direction}
\end{figure}

Figure~\ref{fig:app_hobbs_kick_direction} illustrates this survival selection among all 646 Hobbs-Max DNSs. Among systems losing less than $30\%$ of their total pre-SN binary mass, $73\%$ receive kicks with $\cos\theta<0$, compared with $50\%$ for isotropically distributed kicks. This fraction increases to $95\%$ for systems losing $30$--$50\%$ of their mass. All 134 surviving DNSs that lose more than half their total mass at SN2 receive kicks with a component opposing the exploding star's orbital motion, with a median $\cos\theta=-0.83$.

To examine the role of these kicks in binary survival, we recalculate the immediate post-SN2 orbital configuration with the natal kick set to zero, retaining the pre-SN orbital configuration and mass loss. Of the 134 systems, 88 would be disrupted in the absence of a natal kick. Among the 32 systems in this group that originally merge within a Hubble time, 23 would instead be disrupted. The remaining systems can survive the mass loss alone because of their eccentric pre-SN orbits and the orbital phase at collapse. Thus, survival through SN2 preferentially selects kick directions that can also produce large systemic recoils, helping explain the association between substantial SN2 mass loss and large merger offsets in the Hobbs-Max populations.


\subsection{Sampling uncertainties}
\label{appsubsec:sampling_uncertainties}

The nine Hobbs-Max models contain only $40$--$130$ distinct DNSs each, of which $19$--$80$ merge within $13.8\,{\rm Gyr}$. Although these binaries are repeatedly sampled across hosts and birth locations, the resulting trajectories do not represent independent binary evolutionary histories. To assess whether the differences among models exceed those expected from finite sampling, we bootstrap the distinct DNSs rather than their individual galactic realizations. We otherwise retain the fiducial galaxy model, host-specific SFR weighting, and equal host weighting used in the main analysis, without applying host-association selection. We use 4000 bootstrap realizations to estimate 95\% intervals for the unbound fraction, the fraction merging beyond $5\,R_{\rm half}$, and the median projected offset.

We find that finite sampling does not fully account for the differences in the escaping and large-offset populations of the Hobbs-Max models. For example, MODEL03 (2PMT with PS20) has an unbound fraction of $0.47$, compared with $0.15$ for MODEL21 (1P with S16). Their difference is $0.32$, with a 95\% bootstrap interval of $0.13$--$0.50$, excluding zero. Similarly, the fractions merging beyond $5\,R_{\rm half}$ are $0.57$ and $0.23$, respectively, with a difference of $0.34$ ($0.13$--$0.53$). Thus, at least part of the variation among models adopting the same strong-kick prescription reflects differences in their underlying binary populations rather than finite sampling alone.

The median offsets, however, are less robust, particularly when the population contains comparable contributions from bound and escaping binaries. For MODEL03, the median offset of $9.5\,R_{\rm half}$ has a 95\% bootstrap interval spanning $2.3$--$29\,R_{\rm half}$. Indeed, although MODEL03 has a larger unbound fraction than MODEL01 ($0.47$ versus $0.19$), their median offsets are not distinguishable at the same confidence level. Consequently, while the escape and large-offset fractions reveal differences among the surviving Hobbs-Max populations, the precise median offsets of individual models should not be overinterpreted. Hence, our main conclusions emphasize the broader differences between strong- and moderate-kick populations and the physical mechanisms that shape their merger offsets.

\section{Cumulative delay times and DNS merger efficiencies}
\label{app:dtd}

The intrinsic DTDs discussed in Section~\ref{subsubsec:delay_offsets} describe the time between the formation of a binary on the zero-age main sequence and its merger, considering systems that merge within $13.8\,{\rm Gyr}$. These distributions depend only on the binary population models, without weighting by host star-formation histories or applying host-association selection.

\begin{figure}[t]
    \centering
    \begin{subfigure}[t]{0.4\linewidth}
        \centering
        \includegraphics[width=\linewidth,
        trim={0.4cm 0.4cm 0.4cm 0.4cm}, clip]
        {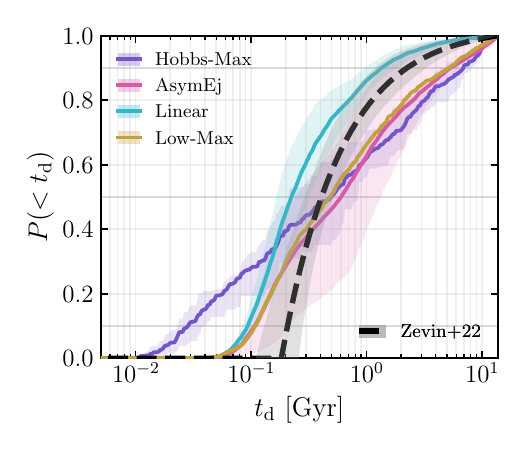}
        \caption{}
    \end{subfigure}
    \hspace{0.02\linewidth}
    \begin{subfigure}[t]{0.4\linewidth}
        \centering
        \includegraphics[width=\linewidth,
        trim={0.4cm 0.4cm 0.4cm 0.4cm}, clip]
        {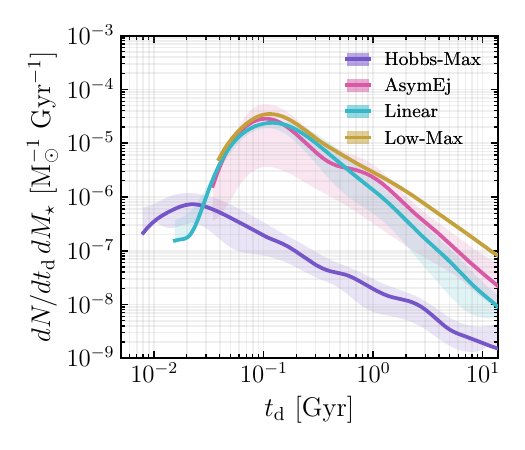}
        \caption{}
    \end{subfigure}
    \caption{
    Intrinsic DNS DTDs from the \texttt{POSYDON} populations. (a) Cumulative distributions for systems merging within $13.8\,{\rm Gyr}$. The dashed black curve and gray band show the cumulative DTD inferred by \citet{Zevin:2022dbo} and its $90\%$ posterior predictive interval. (b) DTDs per unit stellar mass formed at solar metallicity. Colored curves show the equal-weight means across the models within each kick family, with shaded regions spanning their $16^{\rm th}$--$84^{\rm th}$ percentiles.
    }
    \label{fig:dtd_appendix}
\end{figure}

The left panel of Figure~\ref{fig:dtd_appendix} presents their cumulative distributions, from which the merger fractions quoted in Section~\ref{subsubsec:delay_offsets} can be read directly. The differences between the kick prescriptions are particularly apparent at short delays: approximately $19\%$ of Hobbs-Max mergers occur within $50\,{\rm Myr}$, compared with $\lesssim0.5\%$ for the other families. At longer delays, the Linear population accumulates mergers more rapidly, with $86\%$ occurring within $1\,{\rm Gyr}$, compared with $63$--$66\%$ for the other families.

The normalized DTDs describe when DNSs merge, but not how efficiently a stellar population produces merging DNSs. To examine the latter, we calculate the DTD per unit stellar mass formed, using the full \texttt{POSYDON} populations rather than the resampled systems used for the galactic trajectory calculations. Each population model evolves $2\times10^6$ binaries, with primary masses restricted to $6.5$--$150\,M_\odot$. Following the \texttt{POSYDON} normalization procedure \citep{Bavera:2021wmw,2025ApJS..281....3A}, we assign weights to the simulated binaries to account for the total stellar mass formed, including stellar systems outside the simulated parameter range. The corresponding DTD is
\begin{equation}
    \frac{{\rm d}^2N}
    {{\rm d}t_{\rm d}\,{\rm d}M_{\rm form}}
    =
    \sum_{i\in\mathcal{M}}
    w_i\,\delta(t_{\rm d}-t_{{\rm d},i}),
    \label{eq:dtd_permass}
\end{equation}
where $\mathcal{M}$ denotes the systems merging within $13.8\,{\rm Gyr}$ and $w_i$ is the number of binaries represented by simulated system $i$ per unit stellar mass formed. Integrating this distribution gives the merger efficiency, $\eta_{\rm merger}=\sum_{i\in\mathcal{M}}w_i$.

The right panel of Figure~\ref{fig:dtd_appendix} shows that the differences between the kick prescriptions are considerably larger when accounting for their merger efficiencies. The AsymEj, Linear, and Low-Max families yield approximately $10^{-6}$--$10^{-5}$ mergers per $M_\odot$ of stellar mass formed across most models, whereas Hobbs-Max yields only $(0.6$ -$2.4)\times10^{-7}\,M_\odot^{-1}$, consistent with the substantially lower merger rates reported by \citet{Chattaraj:2025rig}. Thus, the larger fraction of prompt mergers under Hobbs-Max does not translate into a larger number of prompt mergers per unit stellar mass formed. Strong natal kicks disrupt most of the progenitor binaries, leaving only $19$--$80$ distinct merging DNSs in each Hobbs-Max model.

\bibliography{references}{}
\bibliographystyle{aasjournalv7}

\end{document}